\documentclass[letterpaper,twocolumn,10pt]{article}
\usepackage{usenix2019_v3}
\usepackage{xurl}
\usepackage{graphicx}
\usepackage{listings}
\usepackage{amssymb}
\usepackage{booktabs}
\usepackage[inline]{enumitem}
\usepackage[labeled,resetlabels]{multibib}

\newcites{C}{Papers in the Agreement-Protocol Corpus}
\makeatletter
\AddToHookWithArguments{cmd/thebibliography/before}{\ifx\@bibitem\@bibitemC\setbiblabelwidth{1000}\else\setbiblabelwidth{#1}\fi\relax}
\newcommand{\citerangeC}[2]{\citeC{#1}--\begingroup\let\cite@adjust\relax\citeC{#2}\endgroup}
\makeatother
\AddToHookWithArguments{cmd/@bibitemC/after}{\hypertarget{cite.#1}{}\ignorespaces}

\def\MainDocument{}
\usepackage{color}
\usepackage{array}
\usepackage[font=small,labelfont=bf,skip=5pt]{caption}
\usepackage{multirow}
\usepackage{xspace}

\newcommand{\pydaf}{\texttt{PyDaf}\xspace}
\newcommand{\tagides}{Tagides\xspace}
\newcommand{\tagidescompressed}{T.\xspace}

\newcommand{\CorpusModeledCount}{93}
\newcommand{\CorpusModeledPct}{84.5\%}
\newcommand{\CorpusProvedCount}{37}
\newcommand{\CorpusProvedPct}{33.6\%}

\makeatletter
\renewcommand\section{\@startsection{section}{1}{\z@}{-2ex plus -0.5ex minus -0.2ex}{1ex plus 0.2ex}{\reset@font\large\bf}}
\renewcommand\subsection{\@startsection{subsection}{2}{\z@}{-1.5ex plus -0.5ex minus -0.2ex}{0.8ex plus 0.2ex}{\reset@font\normalsize\bf}}
\renewcommand\subsubsection{\@startsection{subsubsection}{3}{\z@}{-1.25ex plus -0.5ex minus -0.2ex}{0.5ex plus 0.2ex}{\reset@font\normalsize\bf}}
\renewcommand\paragraph{\@startsection{paragraph}{4}{\z@}{.1ex \@plus .2ex \@minus .1ex}{-0.9em}{\normalfont\normalsize\bfseries}}
\makeatother

\ifdefined\MainDocument
\AtBeginDocument{\lstdefinestyle{pydaf}{style=paper-code,language=Python,aboveskip=0.25em,belowskip=0.1em}\lstdefinestyle{dafny}{style=paper-code,language=Dafny,aboveskip=0.25em,belowskip=0.1em}}
\fi

\newcommand{\hc}[1]{\multicolumn{1}{c}{#1}}
\newcommand{\hstack}[1]{\begin{tabular}{@{}c@{}}#1\end{tabular}}
\newlength{\tabcolw}

\usepackage[table]{xcolor}

\colorlet{tableheadcolor}{gray!30}
\colorlet{tablerowcolor}{gray!15}

\newcommand{\rowcol}{\rowcolor{tablerowcolor}[\tabcolsep][\tabcolsep]}
\newcommand{\headcol}{\rowcolor{tableheadcolor}[\tabcolsep][\tabcolsep]}

\newlength{\savedaboverulesep}\newlength{\savedbelowrulesep}
\newcommand{\headcmidbegin}[1]{\noalign{\global\savedaboverulesep=\aboverulesep \global\savedbelowrulesep=\belowrulesep
           \global\aboverulesep=0pt \global\belowrulesep=0pt}\arrayrulecolor{tableheadcolor}\cmidrule{#1}\noalign{\vskip-\cmidrulewidth}\arrayrulecolor{black}}
\newcommand{\headcmidend}{\noalign{\global\aboverulesep=\savedaboverulesep \global\belowrulesep=\savedbelowrulesep}}

\newlength{\rowpad}
\newcommand{\rowpadtop}{\rule{0pt}{\dimexpr\ht\strutbox+\rowpad\relax}}
\newcommand{\rowpadbot}{\rule[-\dimexpr\dp\strutbox+\rowpad\relax]{0pt}{0pt}}

\newcommand{\topline}{\arrayrulecolor{black}\specialrule{0.1em}{\abovetopsep}{0pt}\arrayrulecolor{tableheadcolor}\specialrule{\belowrulesep}{0pt}{0pt}\arrayrulecolor{black}}

\newcommand{\midline}{\arrayrulecolor{tableheadcolor}\specialrule{\aboverulesep}{0pt}{0pt}\arrayrulecolor{black}\specialrule{\lightrulewidth}{0pt}{0pt}\arrayrulecolor{white}\specialrule{\belowrulesep}{0pt}{0pt}\arrayrulecolor{black}}

\newcommand{\rowmidlinecw}{\arrayrulecolor{tablerowcolor}\specialrule{\aboverulesep}{0pt}{0pt}\arrayrulecolor{black}\specialrule{\lightrulewidth}{0pt}{0pt}\arrayrulecolor{white}\specialrule{\belowrulesep}{0pt}{0pt}\arrayrulecolor{black}}

\newcommand{\rowmidlinewc}{\arrayrulecolor{white}\specialrule{\aboverulesep}{0pt}{0pt}\arrayrulecolor{black}\specialrule{\lightrulewidth}{0pt}{0pt}\arrayrulecolor{tablerowcolor}\specialrule{\belowrulesep}{0pt}{0pt}\arrayrulecolor{black}}

\newcommand{\bottomline}{\arrayrulecolor{white}\specialrule{\aboverulesep}{0pt}{0pt}\arrayrulecolor{black}\specialrule{\heavyrulewidth}{0pt}{\belowbottomsep}}
\newcommand{\bottomlinec}{\arrayrulecolor{tablerowcolor}\specialrule{\aboverulesep}{0pt}{0pt}\arrayrulecolor{black}\specialrule{\heavyrulewidth}{0pt}{\belowbottomsep}}
\newcommand{\FlowEntries}{9,246}
\newcommand{\FlowVenues}{12}
\newcommand{\FlowTitlesQueried}{9,246}
\newcommand{\FlowAbstractsQueried}{8,573}

\newcommand{\FlowUnassessed}{5,438}
\newcommand{\FlowSeeds}{364}
\newcommand{\FlowReferencePositions}{17,699}
\newcommand{\FlowAdded}{194}
\newcommand{\FlowRelevant}{558}
\newcommand{\FlowLikely}{307}
\newcommand{\FlowUncertain}{135}
\newcommand{\FlowOutside}{116}
\newcommand{\FlowRecent}{266}
\newcommand{\FlowEarlier}{41}
\newcommand{\FlowRanked}{234}
\newcommand{\FlowUnranked}{32}

\newcommand{\FlowThreshold}{15}
\newcommand{\FlowRecentSelected}{100}
\newcommand{\FlowEarlierSelected}{10}
\newcommand{\FlowSelected}{110}
\newcommand{\FlowRecentControlOverlap}{54}
\newcommand{\FlowCompleteLists}{46}
\newcommand{\FlowUnverifiedLists}{15}
\newcommand{\FlowIndividualLists}{39}
\newcommand{\FlowAtTen}{14}
\newcommand{\FlowAtTwenty}{6}
\newcommand{\FlowAtThird}{3}
\newcommand{\FlowVenueLineOne}{SOSP, OSDI, EuroSys, USENIX ATC, NSDI, SIGCOMM,}
\newcommand{\FlowVenueLineTwo}{PODC, DISC, DSN, CCS, CRYPTO, and AFT}

\definecolor{codebg}{RGB}{248,249,251}
\definecolor{codeframe}{RGB}{210,214,220}
\definecolor{codekeyword}{RGB}{35,82,145}
\definecolor{codecomment}{RGB}{92,107,113}
\definecolor{codestring}{RGB}{36,113,75}
\lstdefinelanguage{Dafny}{
  morekeywords={assert,bool,case,datatype,decreases,else,ensures,exists,
    false,forall,function,ghost,if,in,int,lemma,match,method,nat,opaque,
    predicate,requires,returns,reveal,seq,set,true,type,var,while},
  sensitive=true,
  morecomment=[l]{//},
  morestring=[b]"
}
\lstdefinestyle{paper-code}{
  basicstyle=\ttfamily\scriptsize,
  keywordstyle=\color{codekeyword}\bfseries,
  commentstyle=\color{codecomment}\itshape,
  stringstyle=\color{codestring},
  backgroundcolor=\color{codebg},
  frame=single,
  rulecolor=\color{codeframe},
  numbers=left,
  numberstyle=\tiny\color{codecomment},
  numbersep=5pt,
  xleftmargin=1.4em,
  framexleftmargin=1.1em,
  columns=fullflexible,
  keepspaces=true,
  breaklines=true,
  showstringspaces=false,
  tabsize=2,
  aboveskip=0.4em,
  belowskip=0.2em
}
\lstdefinestyle{pydaf}{style=paper-code,language=Python}
\lstdefinestyle{dafny}{style=paper-code,language=Dafny}

\title{Paper In, Proof Out: Near-Automatic Verification of Distributed Systems Proofs}
\author{\textup{Afonso Tinoco}\textsuperscript{1,2,4} ~~
\textup{Pedro Ad\~{a}o}\textsuperscript{1,3} ~~
\textup{Bryan Parno}\textsuperscript{4} ~~
\textup{Elaine Shi}\textsuperscript{4}  ~~
\textup{Rodrigo Rodrigues}\textsuperscript{1,2}\\
\textsuperscript{1}T\'{e}cnico (ULisboa) ~~
\textsuperscript{2}INESC-ID ~~
\textsuperscript{3}Instituto de Telecomunica\c{c}\~{o}es ~~
\textsuperscript{4}Carnegie Mellon University
}

\begin{document}

\maketitle

\begin{abstract}
Distributed protocols such as consensus underpin critical systems, yet subtle protocol flaws can go undiscovered for years as paper proofs are hard to review. Machine-checked proofs offer stronger assurance but are rarely built in practice, given the expertise and substantial effort they require.

To challenge this state of affairs, we present \emph{\tagides}, an end-to-end system that takes a distributed-protocol paper and uses AI agents to produce a machine-checked safety proof or a verified counterexample while confining human effort to specification review. \tagides pairs \emph{\pydaf}, a Python DSL supplying distributed-system abstractions and proof-generating tactics compiled to Dafny, with an orchestrator that checks specifications against the paper and freezes them before proof and counterexample search, shrinking the search space and barring agents from altering protocol rules to make proofs pass.

When proving the Streamlet protocol by hand, \pydaf cuts code by $3.5\times$ relative to native Dafny. On ten core protocols, \tagides proves all eight safe ones while producing verified counterexamples on the two flawed ones (Zyzzyva and Original IBFT).
Across \FlowSelected{} consensus papers, single unattended runs model \CorpusModeledCount{} (\CorpusModeledPct{}) and prove safety for \CorpusProvedCount{} (\CorpusProvedPct{}).
\end{abstract}

\section{Introduction}
Distributed protocols are at the core of many computer systems that our society critically relies on.
However, these protocols are often complex, leading to undiscovered subtle flaws due to either protocol- or implementation-level errors.
In cryptocurrencies, for example, implementation-level consensus bugs have split Ethereum's chain, leaving blocks on abandoned branches and disrupting dependent services~\cite{ethereum2016gethfork, ethereum2020gethsecurity}.

While tools for finding implementation-level flaws have received growing attention~\cite{bano2021twins,winter2023byzzfuzz}, protocol-level errors can be equally damaging and have repeatedly gone undetected for years.
For example, Zyzzyva~\cite{kotla2007zyzzyva}, a state-of-the-art BFT protocol published in 2007, contained a safety flaw discovered only a decade later~\cite{abraham2017zyzzyva}.
This was not an isolated case: the same study uncovered a liveness violation in FaB~\cite{martin2005fast}, and the original Istanbul BFT specification~\cite{Lin2017ibft} violated intended safety and liveness properties~\cite{saltini2019ibft}.

At the root of these problems is the complexity of distributed protocols paired with reliance on paper proofs, which are dense and difficult for reviewers and the broader community to validate.
Although machine-checked inductive proofs provide strong correctness guarantees, building them remains costly: the paper's prose must be turned into a precise transition system, the target property typically requires auxiliary invariants, and every protocol, network, and fault transition creates proof obligations. Consequently, systems and distributed computing venues continue to accept new consensus protocols accompanied only by paper proofs.

In this paper, we address this long-standing limitation by achieving a simple but ambitious objective: given a distributed-protocol paper, automatically produce a machine-checked safety proof or a verified counterexample while confining human effort to specification review, without requiring protocol authors or reviewers to become verification experts.

Naturally, recent advances in LLMs and agentic AI make this goal newly plausible, yet applying agents directly faces two intertwined obstacles. First, unconstrained agents must invent low-level state-machine and network encodings alongside protocol invariants, inflating the search space. Second, even when an agent produces a valid proof, a reviewer cannot readily tell whether the proven specification captures the actual protocol and safety claim described in the paper.

To address both challenges, our key insight is to raise the abstraction level at which agents formalize and prove protocols by supplying distributed system abstractions and proof-gener\-ating tactics. Doing so
\begin{enumerate*}[label=(\arabic*)]
\item keeps specifications concise enough for protocol authors or reviewers to validate that the modeled rules and safety claim match the paper, and
\item prunes the agent search space to protocol-specific state, transitions, invariants, and proof steps, reducing search time and cost.
\end{enumerate*}

To realize this insight, we present \emph{\tagides}, an end-to-end paper-to-proof system building on a new distributed computing DSL called \emph{\pydaf}, making the following contributions:
\paragraph{1. Automated paper-to-proof workflow (\S\ref{sec:system-overview}).} The first end-to-end workflow to take a distributed-protocol paper as input and derive a formal specification together with either a machine-checked safety proof or a verified counterexample, limiting human effort to specification correspondence review. We release our paper-to-proof workflows and evaluation scripts as open source.\footnote{\url{https://github.com/xtrm0/paper-in-proof-out}}

\paragraph{2. \pydaf (\S\ref{sec:pydaf}).} A Python DSL for human and agent authors that supplies reusable abstractions for fault-tolerant distributed systems (state machine actions, packet delivery, signatures, and node faults) and proof tactics that generate transition-case and history proofs, compiling to the Dafny program verifier~\cite{leino2010dafny}.\footnote{\url{https://github.com/xtrm0/pydaf}}

\paragraph{3. \tagides Orchestrator (\S\ref{sec:tagides}).} A checkpoint-based orchestration framework that coordinates AI agents across joint specification construction, proof search, and counterexample search upon budget exhaustion, routing Dafny feedback across iterations while keeping the constructed specification fixed and rejecting added assumptions.\footnote{\url{https://github.com/xtrm0/tagides}}

\paragraph{4. Evaluation across ten core consensus protocols (\S\ref{sec:evaluation}).} When proving the Streamlet consensus protocol~\cite{chan2020streamlet} by hand, \pydaf cuts code by $3.5\times$ overall ($8.3\times$ in the proof) relative to \emph{native} Dafny (written directly in Dafny), and when modeling papers from scratch, avoids rule-altering deviations observed across ten native Dafny specifications. Across ten crash-stop, crash-recovery, and Byzantine protocols, \tagides produces machine-checked, expert-accepted safety proofs for all eight safe protocols, yields zero false proofs and constructs verified counterexamples for the other two (Zyzzyva~\cite{kotla2007zyzzyva} and Original IBFT~\cite{Lin2017ibft}), and synthesizes artifacts $6.1\times$ and $4.2\times$ smaller than human native Dafny proofs of QBFT~\cite{saltini2023qbft} and IronFleet Paxos~\cite{lamport2001paxos,hawblitzel2015ironfleet}.

\paragraph{5. A \FlowSelected{}-paper corpus toward routine protocol formalization (\S\ref{sec:eval-corpus}).} As a first step toward making machine-checked safety arguments standard practice, we apply \tagides in single unattended runs across \FlowSelected{} systematically selected, high-impact consensus papers, producing a reusable collection of \CorpusModeledCount{} formal specifications (\CorpusModeledPct{}) and \CorpusProvedCount{} whole-program safety proofs (\CorpusProvedPct{}).

\vspace{3pt}
Together, these provide a viable route to making machine-checked safety arguments part of how distributed protocols are proposed and scrutinized, rather than a separate undertaking left to reviewers, scientists, or verification specialists.

\section{Overview}
\label{sec:system-overview}

\subsection{Challenges in Protocol Verification}
\label{sec:system-overview-challenges}

Automating protocol safety proofs from papers with AI agents and a proof assistant faces two distinct barriers.
First, proving a protocol mixes two kinds of work:
\begin{enumerate*}[label=(\arabic*)]
\item discovering the protocol-specific auxiliary invariants that connect local node steps to global safety, and
\item encoding the surrounding distributed-system machinery (node transitions, packet delivery, faults, signatures, and per-transition case splits across every invariant).
The challenge is that an unconstrained agent must invent that system encoding while also searching for invariants, with the added difficulty that verifier diagnostics report only which proof obligation (logical condition the verifier must check) failed rather than whether the model or the invariant is at fault.
\end{enumerate*}

Second, even when a verifier accepts a proof, acceptance establishes only the formalized statement, not that the proven model, system assumptions, and safety lemma match the protocol in the paper, an assurance gap also seen in large-scale AI-generated mathematical formalizations~\cite{openai2026math,openai2026eth,alpoge2026riemann}.
When AI agents edit files freely during proof search, we observe that although they often draft a reasonable initial model from a paper, failed proof obligations consistently lead them to weaken lemmas
or alter protocol transitions beyond the paper.

\subsection{The \tagides Approach}
\label{sec:system-overview-approach}

Given a distributed-protocol paper, \tagides returns one of three outcomes: a machine-checked safety proof, a verified counterexample execution violating safety, or \emph{unresolved} if neither search finishes within budget.
\tagides comprises two components: \emph{\pydaf}, a Python DSL for writing a protocol \emph{specification} (the protocol model together with its safety claim) and safety proof, and the \emph{\tagides Orchestrator}, which drives agents from the paper to a verified proof or counterexample.

\paragraph{\pydaf: separating the protocol from the machinery.}
\pydaf separates protocol-specific state, messages, actions, system assumptions, and invariants from the shared machinery that composes nodes with a network and splits invariant proofs across transitions (\S\ref{sec:pydaf}). This shrinks the agent search space while keeping specifications compact enough for a human expert to compare directly with the paper.
\pydaf compiles to Dafny~\cite{leino2010dafny}, whose SMT-backed verifier proves routine subgoals automatically (though \pydaf could easily be ported to other provers, as discussed in \S\ref{sec:related-work}).

\textbf{The \tagides Orchestrator.} Rather than letting agents coordinate freely through conversation, the \tagides Orchestrator (\S\ref{sec:tagides}) runs the workflow of Figure~\ref{fig:tagides-workflow}(a)--(c) as an explicit Python program over saved project states, in three stages: \emph{joint construction}, which synthesizes a \pydaf model and safety claim checked by Dafny and by a read-only paper-review agent before freezing the specification; \emph{proof search}, which revises auxiliary invariants and proofs within budget while enforcing the specification freeze and rejecting added assumptions; and, if the proof budget expires, \emph{counterexample search}, which seeks a verified execution violating that same frozen claim.
Once either search verifies a result, human effort is confined to comparing the frozen \pydaf specification against the paper.\space{}

\section{\pydaf: Protocol Models and Proof Tactics}
\label{sec:pydaf}

\subsection{Design Motivation}
\label{sec:pydaf-motivation}

\begin{table*}[t!]
  \centering\small
  \setlength{\tabcolsep}{0pt}\caption{Division of responsibility between the author and \pydaf alongside \pydaf's main constructs. Rows above the mid-rule form the specification reviewed against the paper (\S\ref{sec:tagides-correspondence}); rows below it form the verifier-checked proof.}
  \label{tab:pydaf-responsibilities}
  \begin{tabular}{@{}
      >{\raggedright\arraybackslash\rowpadtop}p{0.24\textwidth}<{\rowpadbot}
      >{\raggedright\arraybackslash\leftskip=0.02\textwidth\rowpadtop}p{0.38\textwidth}<{\rowpadbot}
      >{\raggedright\arraybackslash\leftskip=0.02\textwidth\rowpadtop}p{0.38\textwidth}<{\rowpadbot}
    @{}}

    \topline
    \headcol
    \textbf{Author writes} & \textbf{\pydaf constructs and API} & \textbf{\pydaf generates or supplies} \\
    \midline
    Data/message types, well-formedness, and pure helpers & {\footnotesize\texttt{Actor}} records+nested sum types, {\footnotesize\texttt{WF}}({\footnotesize\texttt{PP}}), {\footnotesize\texttt{TSet}}/{\footnotesize\texttt{TSeq}}/ {\footnotesize\texttt{TMap}}, {\footnotesize\texttt{@Predicate}}, {\footnotesize\texttt{@Function}}({\footnotesize\texttt{Requires}}, {\footnotesize\texttt{ForallE}}) & Base and {\footnotesize\texttt{WF}} subset datatypes (with nonemptiness witnesses) and ghost Dafny predicates/functions \\
    \rowcol
    Component state, initial states, and transitions & {\footnotesize\texttt{Actor}} classes (e.g., {\footnotesize\texttt{Node}}), {\footnotesize\texttt{Init}}, {\footnotesize\texttt{@Action}} ({\footnotesize\texttt{PC}} guards, {\footnotesize\texttt{PP}} updates via {\footnotesize\texttt{C.\_t}}) & Skolemized step-witness datatypes ({\footnotesize\texttt{\_Skol}}), $\mathit{NextStep}$/$\mathit{Next}$ relations, and per-action {\footnotesize\texttt{WF}}  lemmas \\
    Message signing, crash/recovery hooks, fault/quorum bounds, and post-GST $\Delta$ & {\footnotesize\texttt{Message}}, {\footnotesize\texttt{Signable}}, {\footnotesize\texttt{SignableDishonest}}, {\footnotesize\texttt{is\_crashed}}, {\footnotesize\texttt{DefDistributedSystem(Node)}}, {\footnotesize\texttt{DefBehavior}} & {\footnotesize\texttt{HonestHosts()}} and quorums; round network with post-GST delivery ($r + \Delta$); {\footnotesize\texttt{HostStep}}/{\footnotesize\texttt{RoundStep}} across fault models; {\footnotesize\texttt{Behavior}} reachability \\
    \rowcol
    Top-level safety claim over reachable behaviors & Top-level {\footnotesize\texttt{@Lemma}} contract ({\footnotesize\texttt{Requires}} reachability/ preconditions, {\footnotesize\texttt{Ensures}} safety postcondition) & Ghost Dafny safety theorem obligation over reachable behaviors \\
    \rowmidlinecw
    State invariants, lookback/monotonic properties, and step splits & Representative generators and tactics: {\footnotesize\texttt{@ContinuousP}} ({\footnotesize\texttt{requiredInvariants}}), {\footnotesize\texttt{@ContinuousT}}, {\footnotesize\texttt{@MonotonicProperty}}, {\footnotesize\texttt{Explore}} & Behavior-length inductions, dependency ordering, pairwise and first-{\footnotesize\texttt{tick}} lemmas, and exhaustive {\footnotesize\texttt{\_Skol}} case splits \\
    \rowcol
    Helper lemmas and custom branch arguments & {\footnotesize\texttt{@Lemma}} bodies ({\footnotesize\texttt{VarSt}}, {\footnotesize\texttt{Match}}/{\footnotesize\texttt{Case}}, {\footnotesize\texttt{Assert}}, {\footnotesize\texttt{PS}}) & Ghost Dafny proof statements checked alongside SMT-discharged obligations \\
    \bottomlinec
  \end{tabular}
\end{table*}

Machine-checked proofs of protocol safety typically follow the state-machine method~\cite{lamport2002specifying}: an execution starts in an initial state and advances by \emph{actions}, each specifying when a step is allowed and how it changes state. Although states, messages, and actions vary by protocol, every inductive safety argument has the same structure: an invariant must hold in every initial state and survive every protocol, network, and fault step.

In Dafny, both the model and this inductive argument are written by hand. A typical development in the style of IronFleet~\cite{hawblitzel2015ironfleet} declares datatypes for node state and messages, one \emph{predicate} (a Boolean function) per action relating pre- and post-states, a next-state predicate that holds when an action relates two states, and a network and fault layer lifting node steps into system steps. Invariants then need an initialization lemma and a preservation lemma that splits on which action took the step, so branching proof cases grow with invariants times actions and need to be updated when actions change,
while facts that relate different points of an execution, such as ``this vote was cast in an earlier step'', require \emph{history lemmas} proved by explicit induction over the execution.

Writing this machinery from scratch in every Dafny formalization entangles system boilerplate with invariant discovery and complicates specification review (\S\ref{sec:system-overview-challenges}).
\pydaf therefore factors out both kinds of recurring structure by embedding protocol models and proof generators in Python (Table~\ref{tab:pydaf-responsibilities}).

\paragraph{Shared distributed-system model.}
Following IronFleet~\cite{hawblitzel2015ironfleet}, \pydaf separates per-node actions from the network and environment. Its library models the network in discrete rounds (tracking sent-packet histories and signatures) across crash-stop, crash-recovery, and Byzantine fault models (\S\ref{sec:pydaf-transtions-behaviors}).
The author, human or agent, supplies only the protocol-specific pieces: state and message types, node actions, quorum and fault bounds, signing rules, and the safety claim.

\paragraph{Two roles of Python.}
Unlike the network model, per-action case splits and history inductions depend on a protocol's own declarations: Dafny cannot quantify over a protocol's actions before they are declared, and lacks metaprogramming to generate proof cases or lemmas afterward.
\pydaf therefore uses Python in two roles.
As a \emph{modeling and proof DSL}, classes and decorated functions declare datatypes, actions, predicates, functions, and lemmas compiled to Dafny.
As a \emph{metalanguage}, \pydaf records every declaration as a Python object so ordinary Python functions called \emph{tactics} can inspect declared actions and invariants to emit matching next-state relations, exhaustive case splits, and history lemmas (\S\ref{sec:pydaf-invariants}--\S\ref{sec:pydaf-temporal}).
\pydaf checks declaration syntax and expands tactics in Python, delegating type checking and verification to Dafny, with errors mapped back to Python (\S\ref{sec:pydaf-verification}).

\paragraph{Running example.}
To ground each construct in a real protocol without describing a full consensus proof, Sections~\ref{sec:pydaf-datatypes}--\ref{sec:pydaf-temporal} draw self-contained excerpts from our Streamlet~\cite{chan2020streamlet} development (\S\ref{sec:eval-streamlet}).
Every excerpt centers on Streamlet's voting step: blocks belong to numbered \emph{epochs}, nodes cast signed votes for non-root blocks in their current epoch, and a block becomes \emph{notarized} once its ballot collects a quorum of votes.

\begin{figure*}[t]
  \centering
  \begin{minipage}[t]{0.48\linewidth}
    \vspace{0pt}\textbf{\pydaf input (Python)}
    \begin{lstlisting}[style=pydaf]
class Vote(Actor):
  cand: "Block"
  voter: "HostId"
  @Predicate
  def WF(C: "Vote_Base"):
    PP(C.voter._in("AllHosts()"))
    PP(~C.cand._isa(Block.RootBlock))
\end{lstlisting}
  \end{minipage}\hfill
  \begin{minipage}[t]{0.48\linewidth}
    \vspace{0pt}\textbf{Generated Dafny (excerpts)}
    \begin{lstlisting}[style=dafny,firstnumber=28]
datatype Vote_Base = Vote(cand: Block, voter: HostId)
type Vote = t : Vote_Base | Vote_WF(t)
  ghost witness Vote_Witness()
ghost predicate Vote_WF(C: Vote_Base) {
  && ((C.voter in AllHosts()))
  && ((!(C.cand).RootBlock?))
}
\end{lstlisting}
  \end{minipage}
  \par\vspace{1pt}
  \begin{minipage}[t]{0.48\linewidth}
    \vspace{0pt}\begin{lstlisting}[style=pydaf, firstnumber=8]
class Block(Actor):
  epoch: "Epoch"
  data: "BlockData"
  class RootBlock:
    pass
  class Block:
    parent: "Block_Base"
\end{lstlisting}
  \end{minipage}\hfill
  \begin{minipage}[t]{0.48\linewidth}
    \vspace{0pt}\begin{lstlisting}[style=dafny, firstnumber=35]
datatype Block_Base =
  | RootBlock(epoch: Epoch, data: BlockData)
  | Block(epoch: Epoch, data: BlockData,
          parent: Block_Base)
type Block = t : Block_Base | Block_WF(t)
  ghost witness Block_Witness()
\end{lstlisting}
  \end{minipage}
  \par\vspace{1pt}
  \begin{minipage}[t]{0.48\linewidth}
    \vspace{0pt}\begin{lstlisting}[style=pydaf,firstnumber=15]
class Ballot(Actor):
  epoch: "Epoch" = 0
  votes: TSet[Vote] = "{}"
  @Predicate
  def WF(C: "Ballot_Base"):
    PP(ForallE([("v", "Vote")], ["v in C.votes"],
               ["v.cand.epoch == C.epoch"]))
  @Action
  def CastVote(C: "Ballot", T: "Ballot", v: "Vote"):
    PC(~v.cand._isa(Block.RootBlock))
    PC(v.cand.epoch == C.epoch)
    PC(~v._in(C.votes))
    PP(T == C._t(votes=C.votes + f"{{{v}}}"))
\end{lstlisting}
  \end{minipage}\hfill
  \begin{minipage}[t]{0.48\linewidth}
    \vspace{-8pt}\begin{lstlisting}[style=dafny, firstnumber=41]
ghost predicate Ballot_CastVote_Base(
    C: Ballot, T: Ballot_Base, v: Vote) {
  && !v.cand.RootBlock? && v.cand.epoch == C.epoch
  && v !in C.votes && T == C.(votes := C.votes+{v})
}
lemma Ballot_CastVote_WF(
    C: Ballot, T: Ballot_Base, v: Vote)
  requires Ballot_CastVote_Base(C, T, v)
  ensures Ballot_WF(T) {}
datatype Ballot_Skol = Ballot_Skol_CastVote(v: Vote)
ghost predicate Ballot_NextStep(
    C: Ballot, T: Ballot_Base, a: Ballot_Skol) {
  match a case Ballot_Skol_CastVote(v) =>
    Ballot_CastVote_Base(C, T, v) }
\end{lstlisting}
  \end{minipage}
  \caption{Streamlet actor declarations and generated Dafny. Top: a record actor (\texttt{Vote}) emits one constructor, with \texttt{WF} restricting it to a subset type. Middle: nested classes (\texttt{Block}) emit sum-type constructors (\texttt{RootBlock}, \texttt{Block}) sharing outer fields. Bottom: \texttt{Ballot} declares transitions via \texttt{@Action}, emitting a step-witness constructor (\texttt{Ballot\_Skol}), $\mathit{NextStep}$ relation, and \texttt{WF} preservation obligation.}
  \label{fig:streamlet-datatypes}\label{fig:actor-state-machine}
\end{figure*}

\subsection{Actors, Actions, and System Composition}
\label{sec:pydaf-datatypes}\label{sec:pydaf-transtions-behaviors}

A \pydaf program consists of actors, which declare state and transitions, and decorated functions: \texttt{@Predicate} for Boolean properties, written as \texttt{PP} conjuncts (Figure~\ref{fig:actor-state-machine}, lines 4--7),
\texttt{@Function} for pure computations, and
\texttt{@Lemma} for proofs (Figure~\ref{fig:explore-tactic}, lines 11--20), each with optional \texttt{Requires} preconditions and \texttt{Ensures} postconditions, all compiling directly to Dafny declarations.

\paragraph{Actors and well-formed types.}
An \emph{actor} class defines its state with annotated fields and its transitions with \texttt{@Action} methods (Figure~\ref{fig:actor-state-machine}, left),
and compiles to an immutable Dafny datatype (Figure~\ref{fig:actor-state-machine}, right).
Actors without actions model messages and nested protocol data (\texttt{Vote}, \texttt{Block}, Figure~\ref{fig:actor-state-machine} top and middle, respectively).
An actor with only fields is a record (\texttt{Vote}), whereas nested classes define the alternatives of a sum type (\texttt{Block}, either \texttt{RootBlock} or a block with a parent).
Annotations use Python primitives (\texttt{bool}, \texttt{int}), typed collections (\texttt{TSet[T]}, \texttt{TSeq[T]}, \texttt{TMap[K,V]}), other actors, or quoted type names (\texttt{"Block"}, \texttt{"Epoch"}).
Expressions inside clauses can use Python helpers (\texttt{\_in}, \texttt{\_isa}, \texttt{\_t}, \texttt{ForallE}) or write Dafny syntax directly in strings,
which \pydaf passes straight to Dafny's type checker.
A constructor generated from fields alone, however, admits values the protocol never produces, such as a \texttt{Vote} whose candidate is \texttt{RootBlock}.
To exclude such values from the type itself, an actor can declare a well-formedness predicate \texttt{WF} (lines 4--7).
The actor's type then contains only values satisfying the conjunction of the \texttt{PP} clauses in \texttt{WF}, so lemmas over \texttt{Vote} can assume non-root candidates without an extra precondition (line~29).

\paragraph{Actor transitions, behaviors, and \texttt{WF} preservation.}
Following IronFleet~\cite{hawblitzel2015ironfleet}, \pydaf specifies component transitions from source \texttt{C} ($s$) to target \texttt{T} ($s'$) before system composition, as in \texttt{Ballot.CastVote} (Figure~\ref{fig:actor-state-machine}, lines 22--27).
Because actors compile to immutable Dafny datatypes, an action relates source \texttt{C} and target \texttt{T} logically rather than mutating \texttt{C} in place.
Its \texttt{PC} clauses (lines 24--26) state the action's guard (when the step is allowed on \texttt{C} and its arguments), while its \texttt{PP} clauses constrain \texttt{T}, typically equating \texttt{T} to a functional update \texttt{C.\_t(field=\ldots)} that copies \texttt{C} with the named fields replaced (line~27).

Given an initialization predicate $\mathit{Init}$, a \emph{behavior} is a finite execution of the actor: a sequence of states $(s_0,\ldots,s_n)$ starting with $\mathit{Init}(s_0)$, together with a \emph{step-witness} $a_i$ for each step naming the action and arguments that produced it.
A state is \emph{reachable} if it occurs in some behavior.
Following IronFleet's ``Jay Normal Form''~\cite{hawblitzel2015ironfleet,kapritsos2024jnf},
\pydaf \emph{Skolemizes} that action choice into a step-witness sum datatype with one constructor per action (\texttt{Ballot\_Skol}, line~50),
defining $\mathit{NextStep}(s,s',a)$ to hold when step-witness $a$ takes $s$ to $s'$ (lines 51--54),
and $\mathit{Next}(s,s') \equiv \exists a.\,\mathit{NextStep}(s,s',a)$ so proofs over behaviors can split on $a_i$ (\S\ref{sec:pydaf-invariants}).
Every reachable state is well formed because \pydaf requires $\mathit{Init}$ to establish \texttt{WF} and generates, for each action, a lemma that it preserves \texttt{WF} (lines 46--49).

\paragraph{System composition.}

Because actor transitions are local to one component, the author defines message-handling actions on the \texttt{Node} actor, taking sent/received packet sets and timing parameters,
and calls the generic \texttt{DefDistributedSystem(Node)} and \texttt{DefBehavior} to generate the enclosing system and its behaviors.
The generated system holds host-indexed nodes, a fixed honest-host set (with an author-chosen fault bound), and a packet network modeled as a sequence of rounds.
At each behavior index, a \emph{tick}, either a \texttt{HostStep} lifts a declared \texttt{Node} action to one host, recording its sent packets in round $r$ and delivering received packets from earlier rounds $r_0 < r$, or a \texttt{RoundStep} advances the round without changing node state and may inject faulty-host packets.
Discrete rounds support bounded-delay rules under global stabilization time (GST)~\cite{dwork1988consensus}: messages sent at round $r$ after GST must arrive before $r + \Delta$ for an author-replaceable bound $\Delta$, while pre-GST delays remain unbounded, so safety proofs still cover arbitrary message delivery.

\begin{figure}[ht]
  \centering
  \begin{lstlisting}[style=pydaf]
@Predicate
def Signable(M: "Message", h: "HostId"):
  PP(M.v.voter == h)

@Predicate
def SignableDishonest(M: "Message"):
  if CMD_OPTIONS.StreamletVariantTEE:
    PP(false)  # Crash-Fault
  else:
    PP(~M.v.voter._in("HonestHosts()"))  # Byzantine
\end{lstlisting}
  \caption{Streamlet's message-signing predicates, selecting crash-fault (TEE) or Byzantine sender rules.}
  \label{fig:streamlet-signable}
\end{figure}

Every newly signed message entering the network must satisfy protocol-defined signature predicates (Figure~\ref{fig:streamlet-signable}): \texttt{Signable(M, h)} defines whether honest host \texttt{h} may sign \texttt{M}, making partial signatures straightforward to express, and \texttt{SignableDishonest(M)} defines whether faulty hosts may sign \texttt{M}.
Together with per-node crash state, these predicates specify the fault model.
Under crash-stop and crash-recovery faults, \texttt{SignableDishonest} is \texttt{false} so faulty hosts cannot forge messages, and each node carries a Boolean \texttt{is\_crashed} flag that stops it from executing while \texttt{true} (growing monotonically under crash-stop, or reset by a recovery action under crash-recovery).
Under Byzantine faults, \texttt{SignableDishonest} is protocol-defined (line~10), letting faulty hosts replay signed messages or sign under dishonest identities without forging an honest host's signature.

\subsection{Inductive Invariants and Transition Tactics}
\label{sec:pydaf-invariants}\label{sec:pydaf-tactics}

Because \texttt{WF} constrains a single value in isolation, properties relating multiple nodes or the network are stated with \texttt{@ContinuousP} as inductive invariants over reachable system states.
A \texttt{@ContinuousP} function (Figure~\ref{fig:streamlet-vote-invariant}) takes a system state \texttt{C} and universally quantified parameters (lines 5--6), claiming that its \texttt{PP} clauses (lines 12--13) hold whenever its \texttt{Requires} clauses hold (lines 9--11).
Figure~\ref{fig:streamlet-vote-invariant} declares Streamlet's vote invariant $I_1(s)$ this way: whenever an honest holder (\texttt{hid}) holds a \texttt{vote} (line~10) at a valid epoch (line~9) from an honest voter (line~11), that voter also holds it (lines 12--13).

\begin{figure}[ht]
  \centering
  \begin{lstlisting}[style=pydaf]
@ContinuousP(requiredInvariants=[
  "VotePacketImpliesVoterVote",
  "ReceivedVotesAreInSentPackets"])
def VoteImpliesVoterHasVote(
  C: "DistributedSystem", hid: "HonestHostId",
  vote: "Vote"):
  node, voter = C.nodes[hid], C.nodes[vote.voter]
  epoch = vote.cand.epoch
  Requires(Node.ValidEpoch(node, epoch))
  Requires(Node.HasVote(node, vote))
  Requires(vote.voter._in(HonestHosts()))
  PP(Node.ValidEpoch(voter, epoch))
  PP(Node.HasVote(voter, vote))
\end{lstlisting}
  \caption{Streamlet's cross-node vote invariant $I_1$ on state \texttt{C}; \texttt{requiredInvariants} ($R_1$) lists the two packet invariants assumed in the post-state $s'$ when proving preservation of $I_1$.}
  \label{fig:streamlet-vote-invariant}
\end{figure}

\pydaf proves an actor's \texttt{@ContinuousP} invariants together by induction over behavior length (\S\ref{sec:pydaf-datatypes}).
With $\mathit{Inv}(s)$ denoting the conjunction of all invariants $I_i$ on the actor, proving that a step from $s$ to $s'$ preserves $I_i$ assumes $\mathit{Inv}(s)$, so mutually dependent invariants can rely on one another in $s$.
If proving $I_i(s')$ also needs post-state invariants $R_i(s')$, $I_i$ lists them in \texttt{requiredInvariants} (lines 2--3), and \pydaf emits obligation:
~$\mathit{Next}(s,s') \land \mathit{Inv}(s) \land R_i(s')
  \;\Longrightarrow\; I_i(s').$
In the compiled Dafny code for $\mathit{Inv}$, the inductive step proves $R_i(s')$ before $I_i(s')$, so Dafny rejects cycles in \texttt{requiredInvariants} that would lead to mutual dependencies.

Proving one-step lemmas and base invariants (such as the packet invariants in $R_1$, Figure~\ref{fig:streamlet-vote-invariant}) requires checking every transition in $\mathit{Next}$.
Because \pydaf builds $\mathit{NextStep}$ from the declared actions, the \texttt{Explore} tactic reads the same declarations to emit an exhaustive Dafny \texttt{match} on the step-witness (Figure~\ref{fig:explore-tactic}, lines 27--38), splitting system transitions into \texttt{HostStep} (by node action and host honesty, lines 28--35) and \texttt{RoundStep} (lines 36--38), and calling a Python callback (line~10) to populate each branch (lines~32, 37).

\begin{figure*}[ht]
  \centering
  \begin{minipage}[t]{0.48\linewidth}
    \textbf{Base tactic (Python, simplified)}
    \begin{lstlisting}[style=pydaf, basicstyle=\ttfamily\fontsize{6}{7}\selectfont]
def Explore(cls, action, emit_case):
  actor = cls.__name__
  actions = pd.GetActor(actor).actions
  fmt = lambda a: ", ".join(f"{n}: {t}" for n, t in a[2:])
  cases = [f"{actor}_Skol_{name}({fmt(args)})"
           for name, _, args in actions]
  with Match(action):
    for case in cases:
      with Case(case):
        emit_case()
\end{lstlisting}
    \par\vspace{-1pt}\textbf{Lemma call site (\pydaf, compacted)}
    \begin{lstlisting}[style=pydaf, basicstyle=\ttfamily\fontsize{6}{7}\selectfont, firstnumber=11]
@Lemma
def VoteHistoryOneStep(C: "DistributedSystem",
                       T: "DistributedSystem"):
  Requires(DistributedSystem.Next(C, T))
  a = VarSt(lambda sk: DistributedSystem.NextStep(
      C, T, sk), "DistributedSystem_Skol", name="a")
  def prove_case():
    Assert(DistributedSystem.VoteHistoryMonotonic(C, T))
  DistributedSystem.Explore(a, prove_case)
  Ensures(DistributedSystem.VoteHistoryMonotonic(C, T))
\end{lstlisting}
  \end{minipage}\hfill
  \begin{minipage}[t]{0.50\linewidth}
    \vspace{0pt}\textbf{Generated Dafny lemma (abridged)}
    \begin{lstlisting}[style=dafny, firstnumber=21]
lemma DistributedSystem_VoteHistoryOneStep(
    C: DistributedSystem, T: DistributedSystem)
  requires DistributedSystem_Next(C, T)
  ensures DistributedSystem_VoteHistoryMonotonic(C, T) {
  var a: DistributedSystem_Skol :|
    DistributedSystem_NextStep(C, T, a);
  match a {
    case DistributedSystem_Skol_HostStep(id, hostAction) =>
      match hostAction {
        case Node_Skol_Vote(b, sentPkts, rcvdPkts, tick, round) =>
          if (id in HonestHosts()) {
            assert DistributedSystem_VoteHistoryMonotonic(C, T);
          } else { /* ... */ }
        // ... ReceiveVote and other node actions
      }
    case DistributedSystem_Skol_RoundStep(sentPkts, rcvdPkts) =>
      assert DistributedSystem_VoteHistoryMonotonic(C, T);
  } }
\end{lstlisting}
  \end{minipage}
  \caption{Action-case generation via \texttt{Explore}: base Python tactic (top left), lemma call site binding step-witness \texttt{a} via \texttt{VarSt} and applying \texttt{prove\_case} across all branches (bottom left), and the abridged Dafny expansion of \texttt{VoteHistoryOneStep} (right).}
  \label{fig:explore-tactic}
\end{figure*}

Figure~\ref{fig:explore-tactic} illustrates \texttt{Explore} on \texttt{VoteHistoryOneStep}, which proves that recorded votes grow monotonically across one system step: \texttt{VarSt} binds step-witness \texttt{a} from \texttt{Next(C, T)} (lines 15--16)
and \texttt{DistributedSystem.\allowbreak Explore(a, \allowbreak prove\_\allowbreak case)} populates every branch without listing \texttt{\_Skol\_} constructors by hand (line~19).

\subsection{History Lemmas}
\label{sec:pydaf-temporal}

State invariants see only one state at a time, whereas some proofs need facts that relate different points of an execution, such as ``this vote was cast at an earlier step.'' These are the history lemmas of \S\ref{sec:pydaf-motivation}, each of which needs its own induction over the behavior when written by hand.
Two \pydaf generators (Table~\ref{tab:pydaf-responsibilities}) turn single-step facts into behavior inductions.

\paragraph{\texttt{@ContinuousT}.}
A \texttt{@ContinuousT} declaration states a lookback \emph{temporal} property: whenever a condition holds at step $t$, some earlier step $u \le t$ was of a given kind (for example, in Streamlet, if an honest voter holds its own vote at $t$, it took a \texttt{Vote} step at some $u \le t$).
\pydaf generates the induction over behavior length and reuses prefix indices automatically, so the author proves only the newly appended step.

\paragraph{\texttt{@MonotonicProperty}.}
A \texttt{@MonotonicProperty} declaration states that a state quantity never decreases along a behavior, unifying Dafny's separate decreasing-measure inductions across ordered types such as sets (ordered by inclusion, e.g., notarized blocks) and integers (ordered numerically, e.g., the current round).
Given a one-step proof, \pydaf emits pairwise lemmas relating any steps $u \le t$ and functions returning the first index reaching/containing a given value, which custom lemmas call by derived names such as \texttt{Monotonic\_\allowbreak Notarized\_\allowbreak Pairwise\_\allowbreak Instantiate}.

Proofs often combine both generators: \texttt{@ContinuousT} locates an earlier step $u \le t$ whose guard establishes a local fact at $u$, and \texttt{@MonotonicProperty} carries that fact forward from $u$ to $t$ without an author-written induction.

\subsection{Verification and Source-Level Diagnostics}
\label{sec:pydaf-verification}

Accepting a proof requires Dafny to verify the entire generated module, including model obligations, generated invariant and history proofs, and custom lemmas.
Tactics generate proofs for routine steps (such as monotonicity obligations) that Dafny verifies automatically, while the author supplies explicit proof bodies only for protocol-specific obligations (nine in our manual Streamlet proof, \S\ref{sec:eval-streamlet}).
Because Dafny's errors in generated code point to the Dafny lines while authors edit \pydaf source, \pydaf records which source line produced each generated Dafny block and reports both locations on failure, giving authors and \tagides agents source-level feedback.\space{}

\section{The \tagides Orchestrator}
\label{sec:tagides}

Section~\ref{sec:pydaf} showed how \pydaf keeps a protocol specification close to a research paper's description so an expert can review it directly.
For that review to cover what was actually proved, agents searching for a proof must not strengthen guards, weaken claims, or add axioms when obligations fail.
\tagides enforces this boundary in code rather than prompts: a Python workflow over saved project states (\S\ref{sec:tagides-runtime}) coordinates agents to construct and review the \pydaf specification before freezing it (\S\ref{sec:tagides-construction}), restricts proof search (\S\ref{sec:tagides-proof}) and fallback counterexample search (\S\ref{sec:tagides-witness}) to auxiliary lemmas or witnesses without added assumptions, and leaves only the frozen specification for post-run expert review (\S\ref{sec:tagides-correspondence}).

\subsection{\tagides Workflows}
\label{sec:tagides-runtime}

\begin{figure}[t]
  \centering
  \includegraphics[width=\columnwidth]{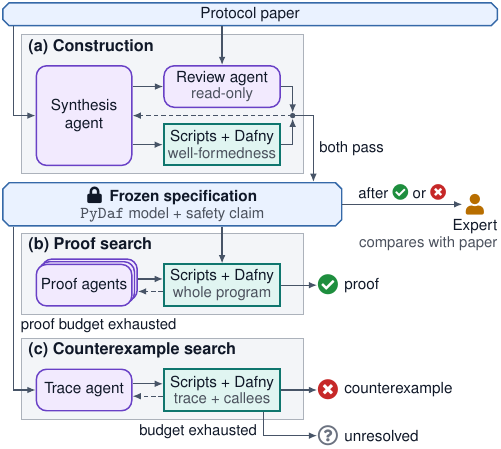}
  \caption{The \tagides workflow. Agents' edits take effect only after scripts check them, and dashed arrows return diagnostics and review findings to the agent. Construction~(a) freezes the specification; both searches start from it, and after a verified proof or counterexample, the expert compares the frozen specification with the paper.}
  \label{fig:tagides-workflow}
\end{figure}

The stages of Figure~\ref{fig:tagides-workflow} rely on three properties of the runtime, which this section describes in turn: the workflow decides which edits take effect; each agent works in isolation, both from other attempts and from sources outside its inputs; and every step is recorded for inspection and replay.

First, to ensure that the workflow rather than the agents decides which edits take effect, a \tagides workflow is a Python program over immutable \emph{checkpoints}.
Each checkpoint snapshots the project directory (such as current \pydaf files) alongside structured state (such as verifier status and source-mapped diagnostics).
Two primitives advance from a chosen checkpoint to a new one without mutating their input: \texttt{run\_agent} runs an LLM agent with a prompt and file-editing tools, and \texttt{run\_script} runs a deterministic check script (such as \pydaf compilation, Dafny verification, and specification-freeze checks).
Because checkpoints are immutable, the Python loop adopts an agent's edit only after \texttt{run\_script} validates its output checkpoint. If a check fails, the workflow discards that candidate and retries from the prior checkpoint (\S\ref{sec:tagides-construction}--\S\ref{sec:tagides-witness}).

To ensure the second property, isolation, \tagides runs every agent and script call in a fresh, writable Docker container copied from its input checkpoint under workflow-defined sandbox and network policies, so agents can neither consult prior formalizations of the target protocol (\S\ref{sec:tagides-construction}) nor interfere with one another.
Because each container starts from an isolated copy, a workflow can also run calls in parallel from one base checkpoint, such as when exploring alternative repairs or proving independent obligations concurrently.
To reconcile parallel branches, a third primitive, \texttt{run\_script\_merge}, takes a base checkpoint, one or more candidate checkpoints, and a workflow-supplied script that selects which changes to import and validates the merged checkpoint.

Finally, to ensure the third property, the runtime records, for every call, the Python call site, input and output checkpoints, file diffs, logs, and the full agent conversation.
The same records let a workflow resume after an interruption, or restart after its script is changed at a later step, without repeating completed calls: the runtime re-executes the script from the start, but whenever a call's input checkpoint and parameters match a recorded call, it returns the recorded output checkpoint instead of launching a container.
This replay is faithful as long as the script's control flow depends only on checkpoint contents and explicit parameters.

\subsection{Joint Model and Safety Construction}
\label{sec:tagides-construction}

Construction is the only stage in which agents may change the protocol model and safety claim, so it is where \tagides checks both against the paper before freezing them.
The two are also interdependent: a safety claim is stated in terms of the model's datatypes, node state, and behaviors, so its meaning depends on representation choices, such as whether agreement compares replica-local logs or client-visible replies.
Joint construction (Figure~\ref{fig:tagides-workflow}(a)) therefore builds the protocol model and the main safety claim together so that state representations and the predicates of the claim align from the outset.
To ensure that the specification comes from the paper rather than prior formalizations of the target protocol, the initial checkpoint contains only the paper PDF, the \pydaf library source, and \pydaf tutorial documentation.
Besides small per-feature examples, that tutorial includes a single end-to-end protocol development, the Streamlet model and proof from Section~\ref{sec:pydaf}, or IBFT 2.0~\cite{saltini2019ibft2} when Streamlet itself is the input paper.
From this checkpoint, a synthesis agent writes the \pydaf protocol model and main safety lemma, and may also sketch initial auxiliary invariants or proof bodies.

Before search begins, the workflow must verify that the constructed model is well formed, without demanding a completed safety proof up front.
Across all stages, check scripts restrict file edits to the protocol directory (discarding any changes to the \pydaf library or workflow scripts), reject added trusted assumptions (such as \texttt{assume} statements or bodyless axioms), and compile the \pydaf source to Dafny.
Dafny must verify all model obligations (WF initialization, WF preservation across declared actions, and nonemptiness of subset types, \S\ref{sec:pydaf-datatypes}) without relying on unproved safety lemmas.
In contrast, for the main safety claim, Dafny checks only that its statement and referenced predicates typecheck and satisfy their call preconditions, leaving its proof to the next stage.

Passing these mechanical checks shows that the draft defines a well-formed transition system, not that it models the protocol in the paper.
If the synthesis agent adds a guard that rules out a message delivery the paper permits, or narrows the fault threshold, Dafny will still verify WF preservation on the restricted model.
\tagides therefore runs a separate, read-only review agent on the same draft, giving it the paper, the \pydaf source, and its Dafny expansion, but no file-editing tools or verifier output, so that it judges the draft against the paper rather than by whether it verifies.
Complementing post-run human review (\S\ref{sec:tagides-correspondence}), the review agent compares the paper's assumptions, transition rules, and target safety property against every actor, action, and predicate in the draft to catch discrepancies while the specification can still be revised.
For each discrepancy, it generates a structured record citing the paper passage, naming the affected declaration or missing behavior, suggesting a fix, and marking the issue as blocking (altering permitted transitions, assumptions, or the safety claim) or non-blocking (minor naming or stylistic notes recorded for the human expert without forcing another revision).
A validation script checks that the report refers to the current draft, covers all required specification elements, and cites passages that exist in the paper.
Whenever a mechanical check fails or the review report contains blocking findings, the workflow returns the source-mapped verifier diagnostics and review findings to the synthesis agent for a new revision; if no draft passes within  budget, the run ends without a specification. Once a single draft passes both checks, \tagides saves it and freezes the specification (the protocol model, the main safety lemma's contract, and all declarations it transitively references), rejecting any later candidate whose normalized generated Dafny declarations for those items change.

\subsection{Verifier-Guided Proof Search}
\label{sec:tagides-proof}

Proof search starts from the saved specification checkpoint and must make two decisions: which agent edits to keep while the proof is still incomplete, and when the proof is complete.
Each iteration of Figure~\ref{fig:tagides-workflow}(b) first checks whether the generated program already verifies and, if obligations remain open within budget, dispatches an isolated proof agent in parallel for each failing lemma with its source-mapped diagnostics. Because each agent starts from the saved checkpoint, it also retains read access to the paper PDF and may consult the paper's invariants and proof sketches.
Within the scope that the freeze leaves editable (\S\ref{sec:tagides-construction}), each agent may write or revise lemma bodies, apply \pydaf's transition tactics and history-lemma generators (Sections~\ref{sec:pydaf-tactics} and~\ref{sec:pydaf-temporal}), and introduce or adjust auxiliary invariants and helper lemmas.

To decide which edits to keep across parallel branches, \texttt{run\_script\_merge} (\S\ref{sec:tagides-runtime}) enforces the edit-scope, frozen-specification, and no-assumption checks of Section~\ref{sec:tagides-construction}, typechecks the generated Dafny, and applies a non-regression rule: merged edits may break no previously verified lemma and introduce at most one new failing helper lemma (allowing obsolete helpers outside the frozen specification to be removed).
Candidates that fail these checks are discarded; otherwise, the workflow adopts the merged checkpoint even if proof obligations remain open, because finding mutually inductive invariants often takes several intermediate edits.

Deciding when the proof is complete requires checking the whole program, because Dafny verifies each lemma against the contracts of the lemmas it calls: strengthening a helper's precondition or calling another incomplete helper can let Dafny accept the edited lemma while breaking its callers or relying on an unproved postcondition, and retaining partially proved checkpoints lets such gaps accumulate across iterations.
The check at the start of each iteration therefore runs Dafny on the entire generated program (model obligations, generated invariant and history obligations, all helper lemmas, and the main safety lemma) and declares a proof only when it finishes with zero errors.
If the budget expires without a proof, counterexample search begins.

\subsection{Counterexample Search}
\label{sec:tagides-witness}

When proof search exhausts its budget, the claim may either be false or merely hard to prove, and counterexample search tries to show that it is false.
A counterexample must refute the exact claim that proof search tried to prove, so the workflow derives its violation goal mechanically from the frozen safety contract.
Let $B$ be a finite candidate execution and $x$ the remaining parameters of the safety lemma, such as two replicas and an epoch or log index.
Write $\mathit{Behavior}(B)$ for $B$ being a behavior (\S\ref{sec:pydaf-transtions-behaviors}), $\mathit{Pre}(B,x)$ for the lemma's remaining preconditions on $(B,x)$, and $\mathit{Safety}(B,x)$ for its safety conclusion.
Negating the safety claim $\forall B, x.\ \mathit{Behavior}(B) \land \mathit{Pre}(B,x) \Rightarrow \mathit{Safety}(B,x)$ yields the violation goal:

\hspace{2em}$\exists B, x.\ \mathit{Behavior}(B) \land \mathit{Pre}(B,x) \land \lnot\mathit{Safety}(B,x).$

Retaining $\mathit{Behavior}(B)$ and $\mathit{Pre}(B,x)$ scopes violations to reachable states: the trace agent must build an execution from a valid initial state, with a step-witness for each step, and parameters $x$ that satisfy every precondition of the safety lemma yet violate its conclusion.

The agent writes this construction as a \emph{counterexample lemma}: a lemma without preconditions whose body builds $B$ and $x$ and proves the violation goal for them.
Such a lemma rarely verifies on the first attempt, because the execution it builds may need specific message delays, view changes, and Byzantine equivocations, and Dafny checks every action guard and signing rule along it.
Counterexample search therefore iterates as proof search does (\S\ref{sec:tagides-proof}): edits are restricted to a dedicated counterexample module, with the specification and violation goal frozen, and the workflow keeps every candidate that typechecks across iterations.

Checking a counterexample requires a narrower scope than proof search's whole-program check: unfinished safety lemmas, including the main one, cannot be required to verify when the claim is false, yet calling an unproved helper lemma would let a false contract fabricate an illegal protocol transition.
To close that loophole without requiring unrelated proofs, the check script verifies that the counterexample lemma has no preconditions or added assumptions and runs Dafny on the model together with every function and lemma the counterexample transitively calls.
A candidate that passes becomes a verified counterexample for expert review (\S\ref{sec:tagides-correspondence}); if the budget runs out first, the run ends as unresolved.

\subsection{Relating the Result to the Paper}
\label{sec:tagides-correspondence}

Assuming that Dafny, \pydaf's compiler, and \tagides' check scripts are correct, and that \pydaf's shared network and fault model (\S\ref{sec:pydaf-datatypes}) is faithful, a verified proof establishes, and a verified counterexample refutes, the frozen contract on the saved model.
Post-run human review therefore compares only the frozen \pydaf specification (Table~\ref{tab:pydaf-responsibilities}), and for a counterexample also its execution, against the paper, aided by the construction-time review report (\S\ref{sec:tagides-construction}), without inspecting proof bodies, auxiliary invariants, or agent transcripts.

What the expert must check depends on whether the run produced a proof or a counterexample.
For a verified proof, soundness with respect to the paper requires that the model omit no initial states, transitions, or fault behaviors permitted by the paper, and that the safety contract assume no extra hypotheses and prove no weaker conclusion than claimed.
For a verified counterexample, the requirement reverses: every step in the counterexample must be permitted by the paper's rules and fault model, and the violated condition must be one the paper claims to guarantee.
When a step relies on a rule the paper leaves underspecified, the expert accepts it only if the encoding follows the paper's text as written, and the counterexample then exposes a gap in the paper's description (Appendices~\ref{sec:zyzzyva-view-change-countermodel}--\ref{sec:ibft-insertion-failure-countermodel}).
Because this check requires only reading \pydaf's protocol declarations rather than writing proofs, a protocol designer or reviewer can perform it without verification expertise. A verified output counts as a result about the paper only after the expert accepts it.

\section{Evaluation}
\label{sec:evaluation}

We evaluate \pydaf and \tagides across five questions. The first two isolate \pydaf:
(1)~how much code \pydaf saves a human author over native Dafny (\S\ref{sec:eval-streamlet}); and
(2)~how \pydaf affects specification fidelity and proof search (\S\ref{sec:eval-modeling}--\S\ref{sec:eval-authoring}).
The remaining three evaluate the end-to-end \tagides system:
(3)~its proof and counterexample rates and costs across ten core protocols (\S\ref{sec:eval-authoring});
(4)~how its synthesized artifacts compare in size and time with human developments (\S\ref{sec:eval-native}); and
(5)~how it scales to \FlowSelected{} systematically selected papers (\S\ref{sec:eval-corpus}).

\subsection{Experimental Setup}
\label{sec:eval-setup}

\paragraph{Benchmark protocols.}
Our core evaluation spans ten distributed consensus protocols covering three fault models: crash-stop Paxos~\cite{lamport2001paxos}, crash-recovery Raft~\cite{ongaro2014raft}, and eight Byzantine fault-tolerant protocols.
Paxos, Raft, and six of the Byzantine protocols have published safety proofs in which no flaws have been found: Streamlet~\cite{chan2020streamlet}, Tendermint~\cite{buchman2018tendermint}, HotStuff~\cite{yin2019hotstuff}, IBFT~2.0~\cite{saltini2019ibft2}, QBFT~\cite{saltini2023qbft}, and PBFT~\cite{castro1999pbft}.
The remaining two have published safety flaws or underspecified transitions in their original descriptions: Zyzzyva~\cite{kotla2007zyzzyva,abraham2017zyzzyva} and Original IBFT (EIP-650)~\cite{Lin2017ibft,saltini2019ibft}.
Including both classes of protocols tests whether \tagides proves valid protocols without ``proving'' flawed ones by silently altering their rules.

\paragraph{Runs, budgets, and metrics.}
A \emph{run} is one end-to-end execution of the workflow in Figure~\ref{fig:tagides-workflow}, starting from the paper-only initial checkpoint (\S\ref{sec:tagides-construction}).
Runs execute in Docker containers with no network access beyond LLM API requests (\S\ref{sec:tagides-runtime}) on a 16-core (32-thread) AMD Ryzen~9 7945HX machine with 64\,GB of RAM, using Dafny~4.11.
Each stage (construction, proof search, and counterexample search) is capped at 10 iterations, where an iteration is a single cycle of its loop in Figure~\ref{fig:tagides-workflow}: one synthesis call and its checks in construction; a whole-program check followed by parallel proof-agent calls (one per failing lemma, capped at two concurrent containers on our machine) and \texttt{run\_script\_merge} in proof search; and one trace-agent call and its witness check in counterexample search.
Core-benchmark runs use GPT-5.6~Sol, while the \FlowSelected{}-paper corpus (\S\ref{sec:eval-corpus}) uses GPT-6.2~Sol, since that experiment ran more recently.
We classify each run as ending in a proof, a counterexample, no result within budget (\emph{unresolved}), or no specification that passes construction (\emph{unmodeled}), and report post-run correspondence acceptance (\S\ref{sec:tagides-correspondence}, performed by a distributed-systems coauthor) separately.
We measure per-protocol artifact size in non-blank, non-comment lines of code (LoC), excluding \pydaf's shared library (3,957 LoC in total, 666 LoC of which are shared distributed-system definitions, generators, and tactics), and measure search cost in wall-clock minutes per stage and LLM input and output tokens.
Network isolation prevents agents from looking up existing formalizations, but it cannot rule out that the models saw public developments of well-known protocols during training.

\subsection{Manual Protocol Verification in \pydaf}
\label{sec:eval-streamlet}

Because \pydaf is designed for human protocol designers as well as AI agents, we first evaluate it without any agent workflow.
An author of this paper developed the Streamlet specification and safety proof twice by hand: first directly in Dafny, which we call \emph{native} Dafny, and then in \pydaf (the running example of Section~\ref{sec:pydaf}).
Developed second, the \pydaf version reused a proof already worked out in Dafny, so this comparison favors \pydaf, particularly in authoring time (Table~\ref{tab:auto-vs-manual}).

Compared with the 4,248-line native Dafny development, the \pydaf development totals 1,197 lines, a $3.5\times$ reduction (Table~\ref{tab:auto-vs-manual}, \S\ref{sec:eval-native}).
The specification, which is what an expert reviews (\S\ref{sec:tagides-correspondence}), shrinks by $1.8\times$ (1,566 to 873 LoC) as actor declarations replace manual datatype, Skolemization, and behavior boilerplate, while the reduction is largest in the proof, which shrinks by $8.3\times$ (2,682 to 324 LoC).
Compiling \pydaf generates 4,992 lines of templated Dafny (3,117 specification and 1,875 proof LoC, or 5.8 Dafny proof lines per \pydaf proof line).

In \pydaf, the author declared twenty properties (seven \texttt{@Lemma} properties, seven \texttt{@MonotonicProperty} declarations, five \texttt{@ContinuousP} state invariants, and one \texttt{@ContinuousT} temporal property), which \pydaf compiled into 113 Dafny lemmas.
To estimate how many of these lemmas need an actual proof, we stripped all 113 lemma bodies from the generated module: 25 still verified automatically, while 88 failed.
Of these 88, the author wrote only nine explicit proof bodies (the seven lemmas plus the inductive step of one \texttt{@ContinuousP} invariant and one \texttt{@ContinuousT} property) and \pydaf generated the other 79, so the proof needs $9.8\times$ as many lemma bodies as the author wrote by hand.

\subsection{Native Dafny versus \pydaf for Modeling from Papers}
\label{sec:eval-modeling}

Before evaluating end-to-end runs, we examine what \pydaf contributes to the construction stage (Figure~\ref{fig:tagides-workflow}(a)) compared with asking agents to formalize papers directly in native Dafny.
For each of the ten core protocols, we gave agents the same paper and ran a separate construction-only run independently in \pydaf and in native Dafny, both with iterative Dafny feedback and read-only review (native Dafny agents received only the paper PDF).
Both \pydaf and native Dafny pro\-duced specs that passed construction (\S\ref{sec:tagides-construction}) for all protocols.

Passing construction, however, does not mean that a specification matches its paper.
A rule-by-rule comparison of the completed specifications against their papers found material deviations, that is, changes to the permitted transitions, assumptions, or safety claim (\S\ref{sec:tagides-construction}), in four of the ten native Dafny models (Zyzzyva, Streamlet, QBFT, and IBFT~2.0).
Three of the four native Dafny deviations share a cause: without \pydaf's separation between message histories and per-node actions, native Dafny agents made a node's step depend on steps the paper does not require.
In two of them, agents conflated \emph{participating} in a protocol step with \emph{learning its signed outcome later}.
In Zyzzyva, the paper allows a replica that has fallen behind to recognize a checkpoint as stable once it collects $f+1$ signed checkpoint messages~\cite[\S3.1]{kotla2007zyzzyva}, yet the native Dafny model also required the replica to have executed the matching history and sent its own checkpoint message, excluding delayed catch-up from the model, and therefore from what the safety proof covers.
In Streamlet, the native Dafny model similarly barred a replica that missed an epoch's proposals from later learning a notarization that depended on the epoch leader's vote signature~\cite[\S3.3--3.4]{chan2020streamlet}.
In QBFT, the native Dafny model instead made the leader's step depend on the receivers', placing receiver-side application validation inside the leader's block-proposal action and thereby ruling out proposals that the leader may send but receivers reject~\cite{saltini2023qbft}.

The paired \pydaf specifications avoided these coupling errors by keeping message observation and receiver checks separate from earlier local or sender steps.
However, \pydaf's structure cannot prevent every deviation: agents can still write an overly strict protocol guard, as both models did when checking block-seal rounds in IBFT~2.0 (excluding valid cross-round seal receipts) and the construction-time review agent missed that discrepancy, underscoring why post-run expert review of the concise \pydaf specification is essential (\S\ref{sec:tagides-correspondence}).

\begin{table*}[t]
  \centering\small
  \setlength{\tabcolsep}{3.8pt}
  \renewcommand{\arraystretch}{1.12}
  \caption{End-to-end \tagides results in \pydaf over five runs per core protocol: eight safe protocols (top) and two with known specification flaws (bottom). Construction time and Spec LoC average all five runs; Proof wall time (min) and Proof tokens (thousands of input and output tokens) report means over successful runs (Succ.) and across all five runs (All); Final LoC averages whole-artifact \pydaf LoC over successful runs.}
  \label{tab:paper-synthesis}
  \settowidth{\tabcolw}{Wall time (min.)}\begin{tabular}{llccrrrrrrrr}
\topline
\headcol
& & & & & \multicolumn{2}{c}{Spec LoC (mean)} & \multicolumn{2}{c}{Proof wall (min)} & \multicolumn{2}{c}{Proof tokens (k)} & \\
\headcmidbegin{1-12}
\cmidrule(lr){6-7}\cmidrule(lr){8-9}\cmidrule(lr){10-11}
\headcmidend
\headcol & & & & & & & & & & & \\
\headcol \multirow{-3}{*}{Protocol} & \multirow{-3}{*}{Fault model} & \hc{\multirow{-3}{*}{\hstack{Proofs\\(S/5)}}} & \hc{\multirow{-3}{*}{\hstack{Expert\\accepted}}} & \hc{\multirow{-3}{*}{\hstack{Constr.\\(min)}}} & \hc{\multirow{-2}{*}{\pydaf}} & \hc{\multirow{-2}{*}{\hstack{Generated\\Dafny}}} & \hc{\multirow{-2}{*}{Succ.}} & \hc{\multirow{-2}{*}{All}} & \hc{\multirow{-2}{*}{Succ.}} & \hc{\multirow{-2}{*}{All}} & \hc{\multirow{-3}{*}{\hstack{Final\\LoC}}} \\\midline
Streamlet~\cite{chan2020streamlet} & BFT & 5/5 & 5/5 & 35.9 & 455 & 1,483 & 78.5 & 78.5 & 340 & 340 & 1,579 \\
\rowcol
IBFT~2.0~\cite{saltini2019ibft2} & BFT & 4/5 & 4/4 & 45.4 & 1,048 & 2,359 & 29.9 & 52.3 & 161 & 266 & 2,219 \\
Raft~\cite{ongaro2014raft} & Crash-recovery & 4/5 & 4/4 & 45.8 & 772 & 1,693 & 202.5 & 300.5 & 429 & 727 & 4,490 \\
\rowcol
Paxos~\cite{lamport2001paxos} & Crash-stop & 3/5 & 3/3 & 28.5 & 607 & 993 & 22.7 & 88.0 & 101 & 482 & 1,222 \\
Tendermint~\cite{buchman2018tendermint} & BFT & 3/5 & 3/3 & 40.5 & 694 & 1,480 & 38.2 & 121.4 & 149 & 707 & 1,763 \\
\rowcol
HotStuff~\cite{yin2019hotstuff} & BFT & 3/5 & 3/3 & 39.3 & 708 & 1,364 & 110.7 & 276.7 & 251 & 880 & 2,626 \\
QBFT~\cite{saltini2023qbft} & BFT & 2/5 & 2/2 & 77.2 & 1,252 & 2,132 & 32.8 & 478.1 & 142 & 1,378 & 2,120 \\
\rowcol
PBFT~\cite{castro1999pbft} & BFT & 1/5 & 1/1 & 63.0 & 1,534 & 2,796 & 112.7 & 224.1 & 199 & 1,216 & 2,440 \\
\rowmidlinecw
Zyzzyva~\cite{kotla2007zyzzyva} & BFT (flawed) & 0/5 & --- & 91.8 & 1,519 & 3,379 & --- & 157.5 & --- & 1,157 & --- \\
\rowcol
Original IBFT~\cite{Lin2017ibft} & BFT (flawed) & 0/5 & --- & 92.3 & 1,115 & 2,193 & --- & 369.1 & --- & 1,087 & --- \\
\bottomlinec
\end{tabular}\space{}
\end{table*}

\subsection{End-to-End Verification Across Ten Core Protocols}
\label{sec:eval-authoring}

We performed five independent runs on each of the ten
core protocols (Table~\ref{tab:paper-synthesis}).
All 50 runs produced a specification that passed construction, taking 28.5 to 92.3 minutes on average per protocol, and therefore the results below concern proof and counterexample search.

\paragraph{Protocol coverage and proof success rate.}
\tagides produced machine-checked, expert-accepted safety proofs for \emph{all eight} safe consensus protocols (100\% protocol coverage), succeeding in 25 of the 40 safe-protocol runs (62.5\%).
Per-protocol success rates ranged from 5/5 on Streamlet and 4/5 on IBFT~2.0 and Raft down to 1/5 on PBFT.
Unresolved runs consume all 10 proof-search iterations (\S\ref{sec:eval-setup}) and account for the higher all-run means in Table~\ref{tab:paper-synthesis}: on QBFT, for example, successful runs needed 32.8 minutes and 142k tokens of proof search on average, versus 478.1 minutes and 1,378k tokens across all five runs.

\paragraph{Zero false proofs and counterexample search.}
Equally important, \tagides produced 0/5 safety proofs on both Zyzzyva and Original IBFT.
On a faithful model of a flawed protocol the safety claim is false, so a proof could succeed only by altering the model or adding assumptions, which the freeze and assumption checks reject (\S\ref{sec:tagides-construction}--\S\ref{sec:tagides-proof}). Proof search therefore exhausted its budget and handed off to counterexample search (\S\ref{sec:tagides-witness}).
Counterexample search (Table~\ref{tab:core-ce-results}) then found verified counterexamples on 4/5 Zyzzyva and 2/5 Original IBFT specifications in \pydaf (versus 3/5 and 1/5 in generated Dafny), all six accepted on expert review as genuine violations under the papers' stated or underspecified rules (\S\ref{sec:tagides-correspondence}).
As a control, running counterexample search on the five frozen Raft specifications in each representation (including the four already proved) found 0/10 counterexamples, ending unresolved.

\begin{table}[ht]
  \centering\small
  \setlength{\tabcolsep}{3pt}
  \renewcommand{\arraystretch}{1.12}
  \caption{Counterexample search on the five frozen specifications per representation for two flawed protocols and a safe Raft control. Found counts searches that produced a verified counterexample; wall time averages those searches (Found) and all five (All).}
  \label{tab:core-ce-results}
  \settowidth{\tabcolw}{Wall time (min.)}\begin{tabular}{llc*{2}{w{r}{\dimexpr(\tabcolw-2\tabcolsep)/2\relax}}}
\topline
\headcol & & & \multicolumn{2}{c}{Wall time (min.)} \\
\headcol \multirow{-2}{*}{Protocol} & \multirow{-2}{*}{Representation} & \multirow{-2}{*}{Found} & \hc{Found} & \hc{All} \\
\midline
 & \pydaf & 4/5 & 414.3 & 335.9 \\
\multirow{-2}{*}{Zyzzyva~\cite{kotla2007zyzzyva}} & Generated Dafny & 3/5 & 209.5 & 160.9 \\
\rowmidlinewc
\rowcol
 & \pydaf & 2/5 & 239.4 & 220.4 \\
\rowcol
\multirow{-2}{*}{Original IBFT~\cite{Lin2017ibft}} & Generated Dafny & 1/5 & 277.1 & 555.8 \\
\rowmidlinecw
 & \pydaf & 0/5 & --- & 176.5 \\
\multirow{-2}{*}{Raft~\cite{ongaro2014raft} (control)} & Generated Dafny & 0/5 & --- & 427.2 \\
\bottomline
\end{tabular}\space{}
\end{table}

Two concrete executions illustrate these counterexamples (Appendices~\ref{sec:zyzzyva-view-change-countermodel}--\ref{sec:ibft-insertion-failure-countermodel}), both exposing underspecified transition guards distinct from the flaws reported in later analyses~\cite{abraham2017zyzzyva,saltini2019ibft}.
On Zyzzyva~\cite{kotla2007zyzzyva}, \tagides constructed a machine-checked 46-transition Byzantine execution with four replicas ($f=1$) in which equivocating view-change reports and a repeated new-view confirmation allow two honest replicas to start the same view with conflicting histories (Appendix~\ref{sec:zyzzyva-view-change-countermodel}).
On Original IBFT~\cite{Lin2017ibft}, \tagides constructed a machine-checked 26-transition execution ($N=4, F=1$) exploiting the EIP-650 specification's unlock-on-insertion-failure rule so that two honest validators finalize conflicting blocks at the same height (Appendix~\ref{sec:ibft-insertion-failure-countermodel}).

\paragraph{Proof search in \pydaf versus generated Dafny.}
To isolate whether starting from \pydaf helps or hinders proof search (versus the same proof search directly on the generated Dafny),
we also ran paired proof searches on the Dafny expansion of each of the 50 saved \pydaf specifications (5 runs for each of the 10 core protocols).
The two representations succeeded on nearly the same specifications: 25 of the 40 safe-protocol specifications in \pydaf versus 26 in generated Dafny, matching on 49 of the 50 pairs, and neither proved a flawed protocol.
Among the 25 jointly successful pairs, the final artifact was smaller in \pydaf on 22, averaging 2,330 versus 2,736 LoC overall, partly because \pydaf's frozen specifications start $2.1\times$ smaller (613 vs.\ 1,309 LoC on those pairs).
Thus, once \pydaf has structured the transition system and emitted its helper lemmas, agents can close the remaining proof obligations in either representation, while authoring in \pydaf yields a smaller artifact in most cases.

\begin{table}[t]
  \centering\small
  \setlength{\tabcolsep}{2.2pt}
  \caption{\tagides' \pydaf vs.\ human developments, manual \pydaf's compiled Dafny, and \tagides reproofs of third-party native Dafny specs. Spec LoC averages all 5 \tagides runs (as Table~\ref{tab:paper-synthesis}); Total LoC and Time average successful runs. Time is construction plus proof search (\tagides), authoring time (human), or proof search (reproofs).}
  \label{tab:auto-vs-manual}
  \resizebox{\columnwidth}{!}{\begin{tabular}{llrrr}
\topline
\headcol \hc{Protocol} & \hc{Development} & \hc{\footnotesize\hstack{Spec\\LoC}} & \hc{\footnotesize\hstack{Total\\LoC}} & \hc{\footnotesize\hstack{Time\\(min.)}} \\
\midline
& \footnotesize{\tagides in \pydaf ($5/5$ proofs)} & 455 & 1,579 & 114.4 \\
& \footnotesize{Manual \pydaf (ours, human)} & 873 & 1,197 & 1 month \\
 & \footnotesize{Manual native Dafny (ours, human)} & 1,566 & 4,248 & 4 month \\
\multirow{-4}{*}{\hstack{\footnotesize{Streamlet}\\\cite{chan2020streamlet}}} & \footnotesize{Generated Dafny (from manual \pydaf)} & 3,117 & 4,992 & --- \\
\rowmidlinewc
\rowcol & \footnotesize{\tagides (\tagidescompressed) in \pydaf ($2/5$ proofs)} & 1,252 & 2,120 & 86.7 \\
\rowcol & \footnotesize{Native Dafny (Saltini, human)} & 7,207 & 13,022 & months \\
\rowcol \multirow{-3}{*}{\hstack{QBFT\\\cite{saltini2023qbft}}} & \footnotesize{Native Dafny (Saltini spec + \tagidescompressed proof)} & 7,207 & 15,021 & 4,788.3 \\
\rowmidlinecw
 & \footnotesize{\tagides (\tagidescompressed) in \pydaf ($3/5$ proofs)} & 607 & 1,222 & 46.5 \\
 & \footnotesize{Native Dafny (IronFleet, human)} & 3,470 & 5,180 & months \\
\multirow{-3}{*}{\hstack{Paxos\\\cite{lamport2001paxos}}} & \footnotesize{Native Dafny (IronFleet spec+\tagidescompressed proof)} & 3,470 & 6,110 & 452.2 \\
\bottomline
\end{tabular}
}
\end{table}

\subsection{Synthesized Artifacts versus Human Developments}
\label{sec:eval-native}

To evaluate whether synthesized specifications and proofs remain concise enough for designers and reviewers, Table~\ref{tab:auto-vs-manual} compares \tagides' successful \pydaf developments on Streamlet, QBFT, and Paxos against human-authored reference proofs: our manual Streamlet developments (\S\ref{sec:eval-streamlet}), Saltini's QBFT development~\cite{saltini2023qbft}, and IronFleet's IronRSL Paxos development~\cite{hawblitzel2015ironfleet}.
Even after excluding liveness modules from both external developments and implementation-refinement modules from IronFleet, their safety modules model features beyond the paper-level core (such as request batching and log truncation in IronRSL), so their size ratios reflect differences in scope as well as in notation.
Successful \tagides runs took under two hours on average on all three protocols, including construction (versus months for human authoring time), and produced artifacts substantially smaller than the human-written native Dafny developments.
On Streamlet, \tagides' artifacts are 1.3$\times$ larger than our manual \pydaf one, with smaller specifications but longer proofs, and 2.7$\times$ smaller than our native Dafny development.
Against Saltini's QBFT and IronFleet's Paxos safety developments, \tagides' specifications are 5.8$\times$ and 5.7$\times$ smaller and its complete artifacts are 6.1$\times$ and 4.2$\times$ smaller, respectively.

To test whether the \tagides Orchestrator's proof-search loop generalizes beyond \pydaf, we also stripped the proof bodies (5,815 and 1,710 LoC, respectively) from Saltini's native QBFT development and IronFleet's Paxos development (in their original Dafny 3.3/3.4 toolchains), kept their human-authored specifications and lemma statements fixed, and ran \tagides once on each to re-prove them (Table~\ref{tab:auto-vs-manual}).
\tagides recovered complete, machine-checked proofs for both.
Re-proving these multi-thousand-line native Dafny specifications took 4,788.3 minutes (nearly 80 hours, 15,021 total LoC) on QBFT and 452.2 minutes (7.5 hours, 6,110 total LoC) on Paxos, versus 32.8 and 22.7 minutes of proof search on successful \pydaf runs (Table~\ref{tab:paper-synthesis}).
These times are not directly comparable, since the re-proofs start from larger specifications on older Dafny versions but reuse the human lemma statements. The controlled comparison, on the same specifications in \pydaf and in generated Dafny, is in \S\ref{sec:eval-authoring}.

\subsection{Formalizing a \FlowSelected{}-Paper Consensus Corpus}
\label{sec:eval-corpus}

Beyond benchmarking success rates and artifact sizes on ten protocols that we chose, we ran \tagides on a systematically selected corpus of \FlowSelected{} consensus papers to test how it scales to protocols we did not choose and to build a reusable collection of formal protocol models and safety claims.
To assemble this corpus without cherry-picking protocols, we screened \FlowEntries{} proceedings entries from 2016--2025 across \FlowVenues{} systems, distributed-computing, and security venues (\FlowVenueLineOne{} \FlowVenueLineTwo{}), selecting the \FlowRecentSelected{} most-cited papers presenting an agreement protocol with an encodable trace-safety claim, plus all \FlowEarlierSelected{} foundational pre-2016 papers cited by at least \FlowThreshold{} of them (Appendices~\ref{sec:corpus-selection}--\ref{sec:corpus-papers}).
Each paper received a single unattended end-to-end run under the same 10-iteration cap per stage, with no per-paper prompt tuning, manual repair, reruns, or post-run human review.

\begin{table}[ht]
  \centering\small
  \setlength{\tabcolsep}{3.5pt}
  \renewcommand{\arraystretch}{1.12}
  \caption{Results across the \FlowSelected{}-paper corpus (one unattended run per paper). $^\dagger$Model fidelity rejected after 10 construction iterations.}
  \label{tab:corpus-results}
  \begin{tabular}{lrrrrr}
\topline
\headcol & & & & \multicolumn{2}{c}{Artifact LoC} \\
\headcmidbegin{1-6}
\cmidrule(l){5-6}
\headcmidend
\headcol & & & & & \\
\headcol \hc{\multirow{-3}{*}{Stage and cohort}} & \hc{\multirow{-3}{*}{$N$}} & \hc{\multirow{-3}{*}{\hstack{Time\\(min)}}} & \hc{\multirow{-3}{*}{\hstack{Tokens\\(k)}}} & \hc{\multirow{-2}{*}{\pydaf}} & \hc{\multirow{-2}{*}{\hstack{Generated\\Dafny}}} \\
\midline
\multicolumn{6}{l}{\emph{Construction (specification LoC)}} \\
\rowcol
\hspace{0.5em}All papers & 110 & 163.2 & 1,565 & 710 & 1,718 \\
\hspace{0.5em}Modeled & 93 & 111.9 & 1,076 & 597 & 1,556 \\
\rowcol
\hspace{0.5em}Unmodeled$^\dagger$ & 17 & 443.8 & 4,241 & 1,329 & 2,605 \\
\hspace{0.5em}Proved & 37 & 68.8 & 637 & 492 & 1,405 \\
\midrule
\multicolumn{6}{l}{\emph{Proof search (total LoC)}} \\
\rowcol
\hspace{0.5em} Proved & 37 & 40.2 & 257 & 1,620 & 2,682 \\
\bottomlinec
\end{tabular}\space{}
\end{table}

Across these single runs (Table~\ref{tab:corpus-results}), \tagides produced specifications passing construction for \CorpusModeledCount{} papers (\CorpusModeledPct{}), averaging 597 \pydaf LoC ($2.6\times$ smaller than generated Dafny), and completed whole-program safety proofs for \CorpusProvedCount{} (\CorpusProvedPct{}, or 39.8\% of modeled papers) in 109.0 minutes end-to-end on average.
The 17 unmodeled papers exhausted all 10 construction iterations on candidate drafts $2.2\times$ larger than accepted models, indicating that construction failures concentrate on larger or less self-contained protocol descriptions.
Of the 56 modeled papers without a proof, 38 exhausted all 10 proof-search iterations and 18 were terminated mid-search by the LLM provider's automated cybersecurity-risk filter (we have requested that the filter settings be changed for research and wait a response). All 56 entered counterexample search (\S\ref{sec:tagides-witness}) and were blocked by the same filter, ending as unresolved.

\section{Related Work}
\label{sec:related-work}

While \tagides is, to our knowledge, the first workflow to automate the path from distributed-protocol papers to machine-checked safety proofs and counterexamples, related techniques complement and can integrate into \pydaf and \tagides.

\paragraph{Model-level proof and invariant search.}
Prior invariant-inference and proof tools assume a formal transition system is already given, so they complement \tagides' proof-search stage rather than replace paper-to-model construction.
Ivy~\cite{padon2016ivy} restricts models to a decidable logic, Veil~\cite{pirlea2025veil} pairs SMT checks with Lean proofs, and Scimitar~\cite{schultz2026scimitar} guides interactive state-predicate proofs with counterexamples.
Automated invariant synthesizers also start from a formal model, searching bounded languages in SWISS~\cite{hance2021swiss}, simulation-pruned candidates in DistAI~\cite{yao2021distai} and DuoAI~\cite{yao2022duoai}, generalized small-instance clauses in IC3PO~\cite{goel2021ic3po}, user predicate pools in Endive~\cite{schultz2022endive}, or symbolic counterexample-to-induction checks with LLM-proposed invariants and TLAPS proofs in I3DP~\cite{cao2026i3dp}.
Kondo~\cite{zhang2024kondo} derives asynchronous regular invariants from proven synchronous crash-fault models, and Basilisk~\cite{zhang2025basilisk} derives provenance invariants from Dafny host steps while leaving final safety to the user.
Once \tagides builds a specification, such synthesizers could seed \texttt{@ContinuousP} invariants during search, while fair-cycle reductions~\cite{padon2018liveness}, ranking functions in LVR~\cite{yao2024lvr}, and compositional controller proofs in Welder~\cite{cai2026welder} could extend \pydaf's history and temporal tactics to liveness.

\paragraph{Proof-generating protocol frameworks.}
Closest to \pydaf are frameworks that, like it, provide reusable structure for protocol models and parts of their proofs, so authors write less by hand.
They differ from \pydaf in what they generate, which fault models they support, and how they can be extended.

\pydaf builds on IronFleet's~\cite{hawblitzel2015ironfleet} host-and-network split, but we generate and enforce the state-machine model at the DSL level directly and make it available for metaprogramming.
More distantly, PSync~\cite{dragoi2016psync} is a programming language for distributed protocols formalization in the crash model.

Tulip's concurrent separation logic~\cite{chang2026tulip} tackles the growth of proof cases with invariants and actions (\S\ref{sec:pydaf-motivation}) from another direction: each invariant declares the state it depends on, so it does not have to be checked against every action, whereas \pydaf keeps the exhaustive case split but generates it.

At the implementation level, IronFleet, Grove-based~\cite{sharma23grove} proofs such as Tulip, and Shipwright~\cite{leung2025shipwright} verify executable code against hand-written specifications, with Shipwright also targeting liveness for a PBFT implementation in Dafny.
This is complementary to our work, since a verified \pydaf model could serve as the protocol-level specification such proofs refine, and Shipwright's reduction of liveness to obligations over pairs of states is a path for extending \pydaf beyond safety.

\paragraph{Choice of verification backend.}
We chose to use Dafny~\cite{leino2010dafny} in \pydaf to facilitate proof automation, since its SMT solver (\S\ref{sec:tagides-correspondence}) can prove routine subgoals automatically, so search focuses on invariants and lemma structure.
However, it could easily be adapted to other provers, such as Coq and Lean, which have a smaller trusted kernel, at the cost of longer proof generation time.
Because \pydaf separates specifications from code generation, adding automation to a \pydaf Lean backend could be done through Lean automation tools such as Aesop~\cite{limperg2023aesop}, Lean-auto~\cite{qian2025leanauto}, Lean-SMT~\cite{mohamed2025leansmt}, and Veil~\cite{pirlea2025veil}.

Tacny~\cite{grov2016tacny,grov2016patterns,tacnyartifact} expands local tactics inside an old Dafny fork, providing a basic level of proof-search guidance, while \pydaf's metaprogramming further allows code generation based on the structure of the actors and actions themselves.

\paragraph{Byzantine protocol verification and testing.}
Prior BFT verification and testing tools rely on hand-written models or test executions rather than deriving safety proofs from papers: ByMC~\cite{konnov2023bymc} provides parameterized symbolic checking and counterexamples for threshold-guarded algorithms, Velisarios~\cite{rahli2018velisarios} verifies standalone BFT protocols in Coq with extraction, and Bythos~\cite{zhao2024bythos} modularly verifies composite BFT protocols in Coq from verified sub-protocols.
Twins~\cite{bano2021twins} and ByzzFuzz~\cite{winter2023byzzfuzz} complement model proofs by testing executable BFT nodes via fault injection and message mutation.

\paragraph{LLM-assisted formalization and verification.}
Closest to \tagides in goal are works that use LLMs to produce formal artifacts, either from a specification given in advance or from one generated from a short prompt and model-checked only on small instances.
In Dafny, prior benchmarks and tools synthesize missing annotations, assertions, or code within fixed program or contract boundaries, including DafnyBench~\cite{loughridge2024dafnybench}, Laurel~\cite{mugnier2025laurel}, dafny-annotator~\cite{poesia2024dafnyannotator}, DafnyPro~\cite{zetzsche2026dafnypro}, and AxDafny~\cite{breen2026axdafny}.
Natural-language-to-TLA+ benchmarks and generators~\cite{bisharat2026nltotla,bisharat2026tlabench,spencer2026tlaprover} translate curated benchmark prompts into TLA+ modules and evaluate or train models via syntax checks (SANY), bounded model checking (TLC) on small fixed instances, and invariant-mutation filters against vacuous specs~\cite{spencer2026tlaprover}.
\tagides targets a harder setting: it formalizes full consensus papers with no reference implementation or input, freezes the reviewed specification so search cannot alter a flawed model, and proves inductive safety for unbounded node and fault counts or constructs a machine-checked counterexample execution.

\section{Conclusion}
\label{sec:conclusion}

This paper presented a paper-to-proof workflow for distributed protocols that outputs machine-checked safety proofs and counterexamples across our core benchmarks.
This research opens the possibility of bringing machine-checked safety into the engineering or scientific discovery and publication loop, letting authors catch subtle protocol bugs during protocol design, while letting program-committee reviewers audit a compact \pydaf specification against the paper instead of combing through dense appendix proofs.

\section*{Acknowledgments}
This work was supported in part by Fundação para a Ciência e a Tecnologia, I.P. (FCT) through PEST
UID/50021/2025\footnote{DOI: \url{https://doi.org/10.54499/UID/50021/2025}} (INESC-ID), and
UID/50008/2025\footnote{DOI: \url{https://doi.org/10.54499/UID/50008/2025}} (Instituto de Telecomunicações),
projects CCloud (ref.~2023.16986.ICDT\footnote{DOI: \url{https://doi.org/10.54499/2023.16986.ICDT}}), and
QShield (ref.~2025.16411.CMU FCT\footnote{DOI: \url{https://doi.org/10.54499/2025.16411.CMU}}),
and the Carnegie Mellon Portugal Program (scholarship SFRH/BD/150869/2021\footnote{DOI: \url{https://doi.org/10.54499/SFRH/BD/150869/2021}}).
This project has received funding from the European Union's Horizon Europe research and innovation programme under Grant Agreement No.~101189689.
We also received support from the National Science Foundation under grant CCF-2318953, a BNY AI Lab award, and an Amazon Research Award.
We thank Instituto Superior Técnico and Oblivious Labs for their support.

\appendix

\clearpage

\section{Selection of the Agreement-Protocol Corpus}
\label{sec:corpus-selection}

To construct the \FlowSelected{}-paper corpus introduced in Section~\ref{sec:eval-corpus} systematically and without conditioning selection on \tagides' outcomes, we selected \FlowRecentSelected{} influential agreement papers published in 2016--2025 and supplemented them with every eligible pre-2016 protocol cited by at least \FlowThreshold{} of those \FlowRecentSelected{} recent works (Figure~\ref{fig:corpus-selection-flow}; full bibliography in Appendix~\ref{sec:corpus-papers}). Because historical works are added on top of the fixed \FlowRecentSelected{} recent slots, including foundational protocols does not displace recent ones.

\begin{figure*}[!t]
  \centering
  \includegraphics[width=\textwidth]{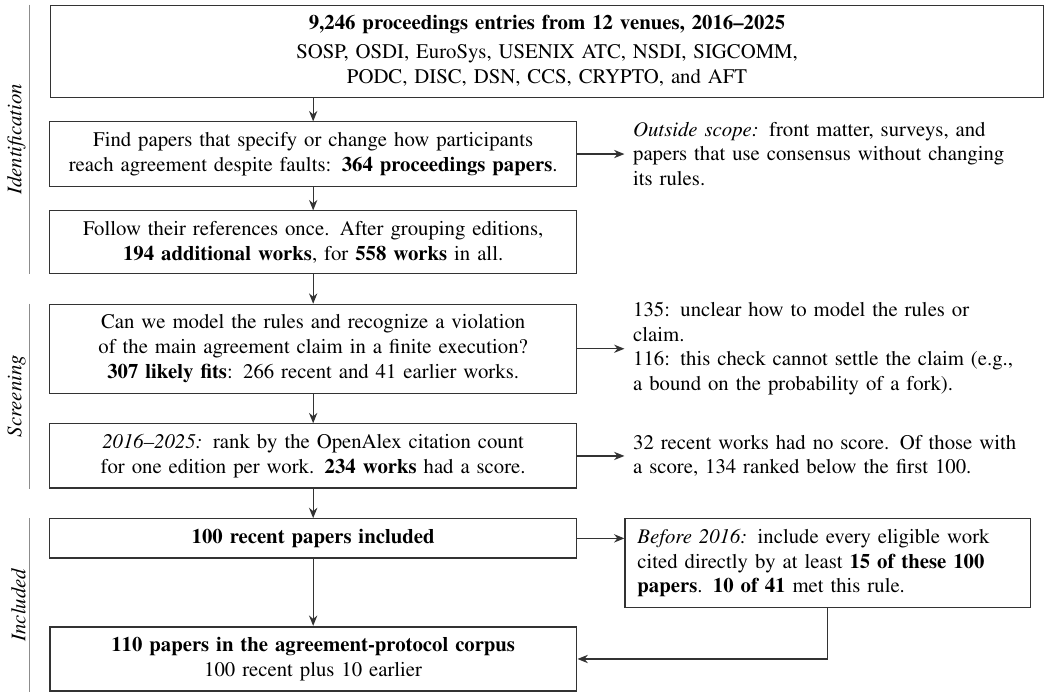}
  \caption{Selection pipeline for the \FlowSelected{}-paper agreement-protocol corpus, organized by PRISMA stages~\cite{page2021prisma} following the layout of Fidalgo et al.~\cite[Fig.~A.1]{fidalgo2023survey}. One-hop reference expansion discovers candidate works, whereas pre-2016 inclusion counts verified citations only from the \FlowRecentSelected{} selected recent papers. The initial \FlowEntries{} proceedings records include front matter and non-research tracks.}
  \label{fig:corpus-selection-flow}
\end{figure*}

\paragraph*{Candidate identification.}
We began from the 2016--2025 proceedings of the \FlowVenues{} systems, distributed-computing, and security venues listed in Figure~\ref{fig:corpus-selection-flow}. Cross-checking 8,660 DBLP records for these venues against publisher and conference tables of contents added 586 missing entries, yielding an inventory of \FlowEntries{} proceedings records. Using titles and abstracts, an initial agent pass scanned this inventory for papers that specify or modify rules by which participants agree on a value, a command order, or a ledger history despite faults, identifying 354 papers without recording an individual verdict for every remaining entry. For example, Vertical Atomic Broadcast qualified because it defines how replicas preserve delivery order across membership changes~\cite{bravo2024vertical}, whereas systems that invoke an unchanged consensus service as a black box were excluded. To check for relevant papers missed by that scan, we ran agreement-related keyword queries over all \FlowTitlesQueried{} titles and all \FlowAbstractsQueried{} entries with an available abstract, recovering 10 additional agreement papers while leaving \FlowUnassessed{} remaining entries with no keyword match uninspected.

Together, the initial scan and keyword check identified \FlowSeeds{} distinct proceedings papers. To capture influential protocols published outside those \FlowVenues{} venues (including preprints, journals, and other conferences), we followed the reference lists of all \FlowSeeds{} proceedings papers one hop (examining works cited by those papers), regardless of whether a citing paper's own agreement claim later passed the safety-fit screen, and without expanding references recursively from newly discovered works. Those \FlowSeeds{} bibliographies contained \FlowReferencePositions{} reference entries in total. Deduplicating citations, grouping preprints and archival versions of each work under one canonical edition (its earliest full archival edition, or earliest dated public version when none existed), discarding unresolved references, and screening for agreement protocols added \FlowAdded{} distinct relevant works (138 from 2016--2025 and 56 from before 2016), bringing the pool to \FlowRelevant{} relevant works (including 502 from 2016--2025). Because screening was agent-assisted and sometimes rested on abstracts alone, this pool cannot be considered exhaustive.

\paragraph*{Safety-claim screening.}
Before running \tagides, we evaluated whether each of the \FlowRelevant{} relevant works provides enough protocol detail to formalize its transition rules and express its primary agreement guarantee as a trace safety property, namely that any violation appears in a finite execution under the paper's stated fault and participation assumptions. Protocols that use randomness solely for liveness pass this screen because two conflicting decisions still form a finite safety violation, whereas protocols whose primary guarantee bounds the probability of a fork do not, because no single finite execution refutes a probabilistic bound. We classified \FlowLikely{} works as likely to admit a formulation of a finite-execution trace safety property (\FlowRecent{} from 2016--2025 and \FlowEarlier{} from before 2016), \FlowUncertain{} as having underspecified rules or claims whose fit remained unclear, and \FlowOutside{} as having safety conditions that do not meet the above requirement.

\paragraph*{Ranking recent works (2016--2025).}
We ranked the \FlowRecent{} eligible 2016--2025 works using citation counts for each work's canonical edition from the October~14, 2026 snapshot of OpenAlex~\cite{priem2022openalex}. OpenAlex supplied scores, including observed zeros, for \FlowRanked{} works, while the remaining \FlowUnranked{} unmatched works were left unranked. Selecting the top \FlowRecentSelected{} works (breaking ties by smallest numeric OpenAlex work ID) yielded 72 papers from the \FlowVenues{} seed venues and 28 from outside venues.\footnote{The 72 seed-venue papers comprise CCS (17), PODC (16), DSN (8), EuroSys (8), SOSP (6), AFT (5), OSDI (4), CRYPTO (2), NSDI (2), SIGCOMM (2), DISC (1), and USENIX ATC (1).} Four of our ten core benchmark papers (HotStuff, Tendermint, Streamlet, and IBFT~2.0) appear in this top-\FlowRecentSelected{} set. To measure how much the safety-claim screen affects this selection, we repeated the same citation ranking across all 502 recent works in the \FlowRelevant{}-work pool without filtering for trace safety: \FlowRecentControlOverlap{} of the \FlowRecentSelected{} papers remain, whereas the other 46 slots would go to works whose primary guarantees lie outside trace safety, such as probabilistic finality (30 works), or whose protocol rules or claims are underspecified (16 works).

\paragraph*{Historical predecessors (pre-2016).}
To also include foundational protocols on which more recent consensus research builds, we counted, for each of the \FlowEarlier{} eligible pre-2016 works, how many of the \FlowRecentSelected{} selected recent papers cite it (counting at most one citation per recent paper even if it cites multiple editions of the earlier work). Because automated citation indexes can miss or mislink references, we counted a citation only when we could verify it in the citing paper's reference list. We recovered complete reference lists for \FlowCompleteLists{} of the \FlowRecentSelected{} selected recent papers and verified individual citations in \FlowIndividualLists{} others, leaving \FlowUnverifiedLists{} without verified references.

Including every eligible pre-2016 work cited by at least \FlowThreshold{} of the \FlowRecentSelected{} selected recent papers added \FlowEarlierSelected{} predecessors (with Ben-Or's 1983 asynchronous agreement paper meeting the threshold at exactly 15 verified citations), completing the \FlowSelected{}-paper corpus. Four more of our ten core benchmark protocols enter through this historical rule (Paxos via its 1998 archival edition~\citeC{AG-2ab7f711d841}, PBFT~\citeC{AG-81a4512eeb44}, Zyzzyva~\citeC{AG-df7b2ec39ff3}, and Raft~\citeC{AG-f5ec4a20b238}), so eight of the ten core protocols appear in the \FlowSelected{}-paper corpus. Of the remaining two, Original IBFT (EIP-650, a GitHub issue) was not cited by the \FlowSeeds{} seed papers, and QBFT (an Enterprise Ethereum Alliance specification) lacked an OpenAlex citation score. Using these verified citation counts, lowering the threshold to 10 citing papers would include \FlowAtTen{} pre-2016 works, raising it to 20 would include \FlowAtTwenty{}, and requiring one third (34 of \FlowRecentSelected{}) would include \FlowAtThird{}. Inspecting the unrecovered reference lists of the remaining \FlowUnverifiedLists{} recent papers could only increase pre-2016 citation counts (potentially admitting additional pre-2016 works while leaving the \FlowRecentSelected{} recent selections unchanged).
\newpage
\section{Papers in the Agreement-Protocol Corpus}
\label{sec:corpus-papers}
Entries~\citerangeC{AG-d1baeab11550}{AG-920b5955edab} list the selected edition of each of the \FlowRecentSelected{} papers from 2016--2025 in descending order of its OpenAlex citation count (Appendix~\ref{sec:corpus-selection}).
Entries~\citerangeC{AG-2ab7f711d841}{AG-2d7ff9db27ab} list the \FlowEarlierSelected{} eligible pre-2016 works cited by at least \FlowThreshold{} of those \FlowRecentSelected{} recent papers, in descending order of their verified citation count within that set.
The corpus index\footnote{\url{https://github.com/xtrm0/paper-in-proof-out/blob/main/formalizations/formalizations.csv}} reports modeling and proof outcomes for all \FlowSelected{} papers.
The artifact repository\footnote{\url{https://github.com/xtrm0/paper-in-proof-out-artifacts}} contains the \CorpusModeledCount{} accepted specifications and \CorpusProvedCount{} verified proofs in \pydaf and generated Dafny, indexed by C1--C\FlowSelected{}.

\begingroup
  \def\section*#1{}\AddToHookNext{cmd/thebibliography/after}{\raggedright}
  \makeatletter
  \let\@auxout\@auxoutC
  \let\@bibitem\@bibitemC
  \let\@biblabel\@biblabelC
  \makeatother

\endgroup
\clearpage

\section{Underspecified View-Change Initialization in Zyzzyva}
\label{sec:zyzzyva-view-change-countermodel}

\begin{figure}[!t]
  \centering
  \includegraphics[width=0.92\linewidth]{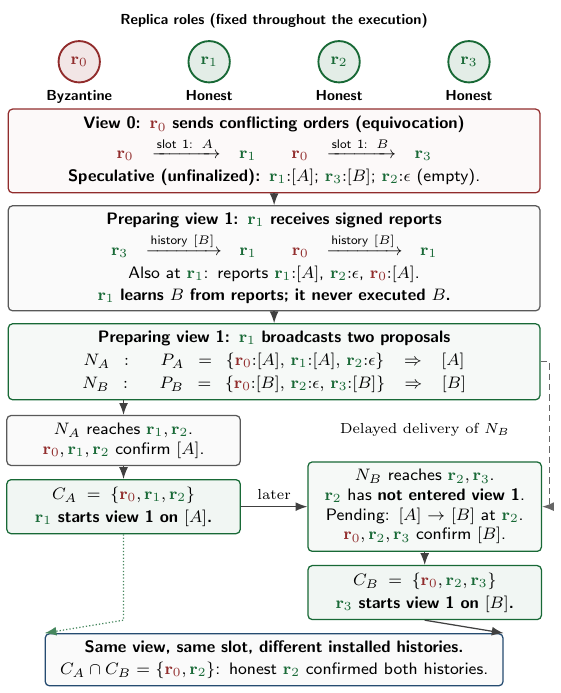}
  \caption{Causal summary of the 46-transition Zyzzyva counterexample ($n=4, f=1$), in which VC3 and VC4 fire more than once before view entry. Notation $r_i{:}H$ denotes $r_i$'s view-change report for speculative history $H$; accusations, broadcasts, and deliveries are grouped, and the trace stops at conflicting view entries before client reply completion.}
  \label{fig:zyzzyva-view-change-countermodel}
\end{figure}

Section~\ref{sec:eval-authoring} reports a Dafny-verified 46-transition counterexample execution found by \tagides on its frozen \pydaf specification of Zyzzyva's 2007 view-change protocol~\cite[Appendix, VC3--VC5]{kotla2007zyzzyva}, in which two honest replicas enter the same view with conflicting initial request histories (Figure~\ref{fig:zyzzyva-view-change-countermodel}). In this section, we detail how missing per-view one-shot guards in rules VC3 and VC4 permit this execution and how \tagides models and verifies it.

During a Zyzzyva view change, replicas send the new primary signed view-change reports containing their tentative (\emph{speculative}) local request histories, which have not yet finalized at clients and may be rolled back across views. Under rule VC3, the new primary gathers $2f+1$ valid reports, computes an admissible initial history supported by those reports, and broadcasts a \textsc{new-view} message carrying the supporting report set. Under rule VC4, a replica receiving a valid \textsc{new-view} message adopts its proposed history and broadcasts a confirmation; once a replica collects $2f+1$ matching confirmations, it enters the target view with that history installed. Rule VC5 states the intended safety invariant that two correct replicas starting the same view never install conflicting base histories. However, VC3 and VC4 state enabling conditions for proposing and confirming a \textsc{new-view} message without restricting the primary to one proposal per target view or preventing a replica still awaiting view entry from replacing its pending confirmation when another valid \textsc{new-view} arrives. As written, these rules allow a primary to propose, and an awaiting replica to confirm, conflicting \textsc{new-view} messages for the same view. Because \tagides' synthesized \pydaf specification encodes VC3 and VC4 directly from their stated enabling conditions, both actions remain enabled until the replica enters the target view.

\paragraph*{Execution walkthrough.}
The counterexample execution found by \tagides uses four replicas with $f=1$ Byzantine fault (quorum size $2f+1=3$), where $r_0$ is faulty and $r_1, r_2, r_3$ follow the formalized protocol rules. In view~0, faulty primary $r_0$ equivocates at slot~1, sending order $A$ to $r_1$ and a distinct order $B \ne A$ to $r_3$, while $r_2$ receives neither; replicas $r_1, r_2, r_3$ therefore hold speculative histories $[A]$, $\epsilon$ (empty), and $[B]$, respectively.

Before view~1 begins, honest $r_3$ sends view-1 primary $r_1$ a view-change report carrying $[B]$, while faulty $r_0$ sends equivocating reports carrying $[A]$ and $[B]$. Together with $r_1$'s own report $[A]$ and $r_2$'s empty report $\epsilon$, honest primary $r_1$ now holds four reports from which it can form two distinct three-report sets: $P_A = \{r_0{:}[A],\, r_1{:}[A],\, r_2{:}\epsilon\}$, in which $[A]$ has $f+1=2$ supporters $\{r_0, r_1\}$, and $P_B = \{r_0{:}[B],\, r_2{:}\epsilon,\, r_3{:}[B]\}$, in which $[B]$ has $f+1=2$ supporters $\{r_0, r_3\}$ (note that $r_1$ learns $B$ from received reports without having executed $B$ locally). Because both report sets satisfy VC3's enabling conditions and $r_1$ has not yet entered view~1, VC3 allows $r_1$ to broadcast two \textsc{new-view} messages, $N_A$ and $N_B$.

Message $N_A$ reaches $r_1$ and $r_2$ first, while $N_B$ is delayed in the network. Replicas $r_1$ and $r_2$ confirm $[A]$; combined with $r_0$'s confirmation, quorum $C_A = \{r_0, r_1, r_2\}$ allows $r_1$ to start view~1 with installed history $[A]$.\footnote{Each quorum counts the entering replica's own confirmation via self-delivery, making explicit how local state satisfies VC4's rule of sending confirmations to ``all other replicas.''} Before $r_2$ collects enough confirmations to enter view~1, $N_B$ arrives at $r_2$ and $r_3$. Because $r_2$ has not yet started view~1 and VC4 does not lock its first confirmation, $r_2$ processes $N_B$, overwrites its pending choice, and confirms $[B]$; quorum $C_B = \{r_0, r_2, r_3\}$ then allows $r_3$ to start view~1 with installed history $[B]$. Although $C_A \cap C_B = \{r_0, r_2\}$ contains honest replica $r_2$, its two confirmations before view entry defeat the quorum-intersection argument.

\paragraph*{Specification gap and verification.}
Restricting the primary to one proposal per view in VC3 and locking an honest replica's first confirmation in VC4 excludes this execution, but VC3--VC4 omit both guards and leave readers or implementers to infer them from VC5's intended invariant. This single-view specification gap is distinct from the cross-view history-selection flaw identified and repaired by Abraham et al.~\cite{abraham2017zyzzyva}. The trace refutes VC5 at view entry rather than producing conflicting client replies: rule VC5 requires two correct replicas starting a view to share identical ``confirmed bases,'' treating the initial history adopted upon entering the view as equivalent to holding a commit certificate~\cite[Appendix, VC5]{kotla2007zyzzyva}. Following that clause, \tagides' synthesized specification checks agreement on the full initial histories installed upon entering view~1 ($[A]$ versus $[B]$, rather than only checkpoints already finalized before the view change, which are $\epsilon$ at both replicas) and stops once $r_1$ and $r_3$ enter view~1. As required by Section~\ref{sec:tagides-witness}, Dafny verified the precondition-free counterexample lemma encoding this 46-transition trace together with the protocol model and all 327 transitive function and lemma dependencies with zero errors.
\clearpage

\section{Underspecified Block Insertion in Original IBFT}
\label{sec:ibft-insertion-failure-countermodel}

\begin{figure}[t]
  \centering
  \includegraphics[width=\linewidth]{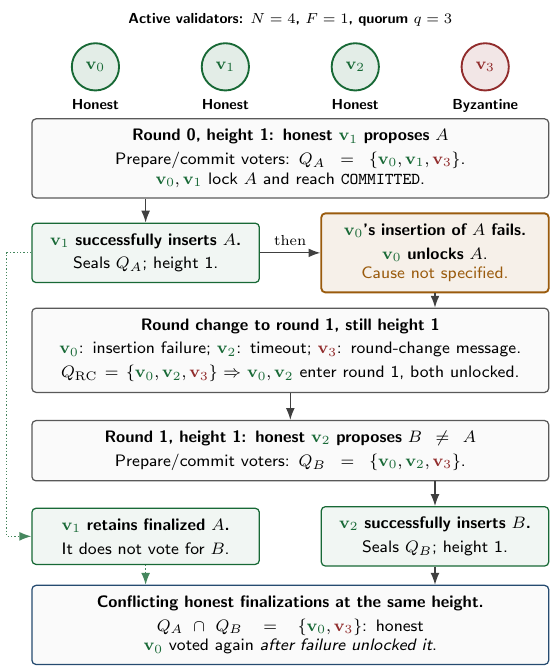}
  \caption{Causal summary of the 26-transition Original IBFT execution ($N=4, F=1$, quorum $q=3$). Delivery and message-processing steps are grouped. After $v_1$ finalizes $A$, an insertion failure causes honest $v_0$ to unlock $A$ and join $Q_B$ in round~1, enabling $v_2$ to finalize a conflicting block $B \ne A$ at height~1.}
  \label{fig:ibft-insertion-failure-countermodel}
\end{figure}

Section~\ref{sec:eval-authoring} reports a Dafny-verified 26-transition counterexample execution found by \tagides on its frozen \pydaf specification of Original IBFT (EIP-650)~\cite{Lin2017ibft}, in which two honest validators finalize blocks with distinct payloads at the same chain height (Figure~\ref{fig:ibft-insertion-failure-countermodel}). In this section, we detail how EIP-650's unguarded unlock-on-failure transition permits this execution and how \tagides models and verifies it.

In EIP-650, once a validator locks on a proposed block and collects a commit quorum to enter \textsc{committed}, it attempts to insert the sealed block into its local chain: EIP-650's state machine transitions to \textsc{final committed} when insertion succeeds, and instructs the validator to \emph{unlock} the block and initiate a round change when insertion fails. The problem is that EIP-650's insertion-failure discussion explicitly encompasses both bad and valid blocks without restricting when local insertion can fail at an honest validator. Accordingly, \tagides' synthesized \pydaf specification models local insertion success or failure as a nondeterministic outcome at each validator, allowing the following safety-violating execution.

\paragraph*{Execution walkthrough.}
The counterexample execution found by \tagides runs over an active committee of $N=4$ validators with $F=1$ Byzantine fault, where $v_0, v_1, v_2$ are honest, $v_3$ is faulty, and every prepare, commit, and round-change quorum requires $2F+1=3$ distinct active validators.\footnote{The counterexample proof defines the specification's uninterpreted host-count function as \texttt{NumHosts() == 5} (four active committee validators $v_0$--$v_3$ plus an inactive host $v_4$ that never votes, satisfying the specification's active-committee fault bound), exhibiting one valid configuration interpretation that violates agreement in a precondition-free counterexample lemma (\S\ref{sec:tagides-witness}).} At height~1, round~0, honest proposer $v_1$ proposes block $A$. Prepare votes from quorum $Q_A = \{v_0, v_1, v_3\}$ lock $v_0$ and $v_1$ on $A$, and matching commit votes advance both to \textsc{committed}. Validator $v_1$ then succeeds in inserting $A$ with three committed seals, finalizing $A$ at height~1.\footnote{Quorums count each validator's own genuine vote once. EIP-650's prose refers to collecting seals from ``other validators'' without specifying local self-accounting; an interpretation requiring three \emph{peer} seals in addition to the inserter would exclude these certificates.}

Validator $v_0$'s local insertion of $A$ next fails; following EIP-650's failure rule, $v_0$ unlocks $A$ and broadcasts a round-change message. Meanwhile, honest validator $v_2$, which has not yet processed round~0's proposal, times out without acquiring a lock. Round-change messages from $Q_{\mathrm{RC}} = \{v_0, v_2, v_3\}$ move $v_0$ and $v_2$ to round~1 at height~1 with both validators unlocked. Honest proposer $v_2$ then proposes a block $B$ with a different payload ($B \ne A$); prepare and commit votes from quorum $Q_B = \{v_0, v_2, v_3\}$ certify $B$, and $v_2$ successfully inserts $B$ at height~1 while $v_1$ retains finalized block $A$.

Although quorum intersection $Q_A \cap Q_B = \{v_0, v_3\}$ contains honest validator $v_0$ and an ordinary round change preserves locks, EIP-650's insertion-failure branch erased $v_0$'s lock after $v_1$ had already finalized $A$, allowing $v_0$ to vote for $B$ and producing conflicting honest finalizations (\textsc{final committed}) with distinct block payloads at height~1.

\paragraph*{Specification gap and verification.}
In this trace, honest validators $v_1$ and $v_0$ start from the same parent chain and attempt to insert the same valid, quorum-sealed block $A$, yet $v_1$'s insertion succeeds while $v_0$'s fails. Consequently, an implementation in which inserting a valid certified block always succeeds will not hit this failure branch unless a local environment error (such as storage failure or resource exhaustion) causes insertion to fail. However, EIP-650 specifies the unlock-on-failure transition without restricting when local insertion may fail at an honest validator, a specification gap distinct from the round-change locking flaws analyzed by Saltini and Hyland-Wood~\cite{saltini2019ibft}. Ruling out this execution requires stating a deterministic-insertion assumption in the protocol specification rather than leaving readers or implementers to guess which local failures are safe. As required by Section~\ref{sec:tagides-witness}, Dafny verifies the precondition-free counterexample lemma encoding this 26-transition trace together with the protocol model and all called helpers (checking every protocol guard and signature rule across 15,780 proof assertions) with zero errors and zero timeouts.

\end{document}